\pdfoutput=1
\documentclass[
aps,
pra,
amsmath,
amssymb,
groupedaddress,
twocolumn,
superscriptaddress,
notitlepage,
nofootinbib,
longbibliography
]{revtex4-2}

\usepackage[final]{graphicx}
\usepackage{times,bbm,amsmath,amssymb,amsthm}
\usepackage{color}
\usepackage[dvipsnames]{xcolor}
\usepackage[colorlinks=true,citecolor=blue,linkcolor=blue]{hyperref}
\hypersetup{
    allcolors = {blue},
}

\usepackage{cleveref}
\usepackage{float}
\usepackage{multirow}
\usepackage[caption=false]{subfig}
\usepackage{verbatim}
\usepackage[greek,english]{babel}
\usepackage{booktabs}
\usepackage{bm}
\usepackage{enumitem}
\usepackage{physics}
\usepackage{tikz}
\usepackage{pifont}
\usepackage{soul}

\begin{document}
\nocite{REVTEX42Control,apsrev42Control}

\title{Optimally engineering two-photon bosonic states with heralded linear optics}

\author{Tommaso Francalanci}
\affiliation{
Dipartimento di Fisica, Sapienza Universit\`a di Roma,
Piazzale Aldo Moro 5, 00185 Roma, Italy
}

\author{Massimo Palladini}
\affiliation{
Dipartimento di Fisica, Sapienza Universit\`a di Roma,
Piazzale Aldo Moro 5, 00185 Roma, Italy
}

\author{Taira Giordani}
\affiliation{
Dipartimento di Fisica, Sapienza Universit\`a di Roma,
Piazzale Aldo Moro 5, 00185 Roma, Italy
}

\author{Eugenio Caruccio}
\affiliation{
Dipartimento di Fisica, Sapienza Universit\`a di Roma,
Piazzale Aldo Moro 5, 00185 Roma, Italy
}

\author{Nicol\`o Spagnolo}
\affiliation{
Dipartimento di Fisica, Sapienza Universit\`a di Roma,
Piazzale Aldo Moro 5, 00185 Roma, Italy
}

\author{Riccardo Albiero}
\affiliation{Istituto di Fotonica e Nanotecnologie, Consiglio Nazionale delle Ricerche (IFN-CNR), Piazza Leonardo da Vinci 32, 20133 Milano, Italy}

\author{Francesco Ceccarelli}
\affiliation{Istituto di Fotonica e Nanotecnologie, Consiglio Nazionale delle Ricerche (IFN-CNR), Piazza Leonardo da Vinci 32, 20133 Milano, Italy}

\author{Giacomo Corrielli}
\affiliation{Istituto di Fotonica e Nanotecnologie, Consiglio Nazionale delle Ricerche (IFN-CNR), Piazza Leonardo da Vinci 32, 20133 Milano, Italy}

\author{Roberto Osellame}
\affiliation{Istituto di Fotonica e Nanotecnologie, Consiglio Nazionale delle Ricerche (IFN-CNR), Piazza Leonardo da Vinci 32, 20133 Milano, Italy}

\author{Ulysse Chabaud}
\affiliation{DIENS, \'Ecole normale sup\'erieure, PSL University, CNRS, INRIA, 45 rue d’Ulm, Paris, 75005, France}

\author{Fabio Sciarrino}
\email{fabio.sciarrino@uniroma1.it}
\affiliation{
Dipartimento di Fisica, Sapienza Universit\`a di Roma,
Piazzale Aldo Moro 5, 00185 Roma, Italy
}

\begin{abstract}

Photonic platforms combining single-photon sources, programmable linear-optical circuits, and single-photon detectors offer a versatile route to engineer and control multiphoton states for quantum technologies. Measurement-induced nonlinearities extend the set of accessible multiphoton states beyond the manifolds reachable by linear optics within the total Fock space, called orbits, at the cost of a probabilistic preparation when targeting pure states. This leads to a trade-off between the fidelity with the target state and the probability that the preparation succeeds. While state-of-the-art implementations balance these quantities through global numerical optimization, predictive laws governing their interplay are largely missing. Here, we show that for two-photon states and any heralding scheme, the maximum achievable fidelity, the success probability, and the optimal trade-off between them are determined by the singular values in the Takagi decomposition of a matrix representation of the target state, and we derive closed-form expressions for vacuum heralding. We then experimentally test our results on a programmable integrated photonic processor, adopting a full quantum-state tomography framework to study state-preparation protocols capable of reaching states beyond the passive linear-optical orbit. For two-photon states in two and three modes, we compare passive and conditional preparation schemes on the same sets of random target states, and investigate the trade-off between fidelity and success probability. We find that schemes allowing exact state preparation are not necessarily the ones leading to optimal performance, already in a noiseless scenario and even more markedly in the presence of experimental imperfections. Overall, our results provide a characterization of the preparation of arbitrary two-photon states and establish a practical framework for future implementations of heralded linear optics.

\end{abstract}

\maketitle

\section*{Introduction}

The ability to prepare and manipulate complex quantum states is a fundamental requirement for quantum information processing, quantum simulation, and quantum computing. In recent years, integrated photonic platforms combining deterministic single-photon sources, programmable linear-optical circuits, and single-photon detectors have emerged as a promising architecture for large-scale quantum technologies \cite{Kok2007, Flamini2018}. Their intrinsic compatibility with mature fabrication techniques makes them attractive candidates for the implementation of increasingly complex quantum protocols \cite{Giordani2023, Wang2020}. In this context, passive linear optics provides an experimentally accessible framework for manipulating photonic states. However, the set of states reachable from a fixed Fock-state input through passive linear-optical transformations forms only a low-dimensional orbit within the full Hilbert space \cite{Migdal2014, Escartin2019, Mamon2025}. 

\begin{figure}[t]
    \centering
    \includegraphics[width=\linewidth]{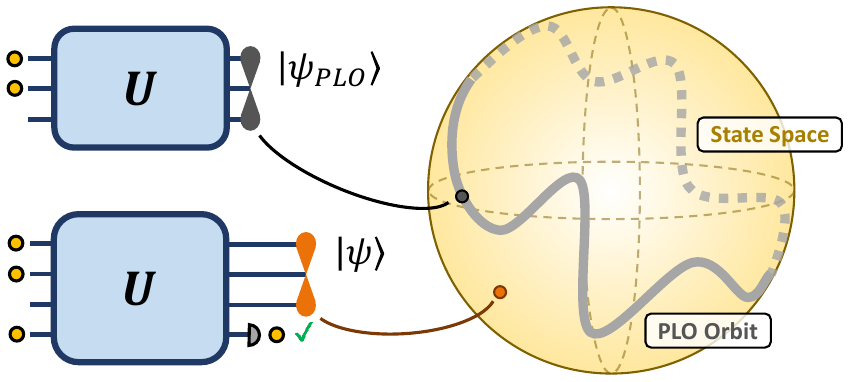}
    \caption{\textbf{Conceptual comparison between passive and heralded linear-optical state preparation.}
    Top: passive linear optics (PLO), where a fixed Fock-state input evolves through a linear interferometer, generating output states restricted to the passive linear-optical orbit. Bottom: heralded linear optics, where ancillary resources and conditional measurements enable the preparation of states beyond the PLO orbit. The sphere schematically represents the Hilbert space of pure quantum states, while the gray curve denotes the low-dimensional manifold of states accessible through passive linear optics.}
    \label{fig:conceptual}
\end{figure}

A standard route to overcome this limitation exploits measurement-induced nonlinearities \cite{Knill2001, Lapaire2003, Scheel2003}. In particular, heralding techniques, in which ancillary modes are measured and only specific outcomes are retained, have become a central tool for photonic quantum information processing. Such protocols can effectively extend the set of available transformations and enable the generation of quantum states that cannot be obtained through passive linear optics alone \cite{Aniello2006,Vanmeter2007,Gubarev2020,Fldzhyan2021, Fldzhyan2023,deGliniasty2024,Forbes2025,Francalanci2026,Aralov2026,Held2026}, as shown schematically in Fig.~\ref{fig:conceptual}. For two-photon states, the resources required for exact preparation are by now well understood: an arbitrary two-photon state over $m$ modes can be prepared from $m$ single photons with heralding on a single auxiliary mode \cite{deGliniasty2024,Aralov2026}, with the two-photon, two-mode case already addressed in early work \cite{Aniello2006}, while recent work has experimentally demonstrated the heralded preparation of a family of two-photon, two-mode entangled states \cite{Held2026}.

Since heralding is inherently probabilistic, the performance of these protocols is characterized by two figures of merit: the fidelity of the prepared state with the target state and the success probability of the heralding event. Both are relevant in practice, for instance when imperfect resource states are subsequently distilled into higher-fidelity ones, as in magic-state distillation protocols \cite{Bravyi2005}, where the optimal operating point depends not only on the achievable fidelity but also on the preparation rate. However, how these two quantities depend on the target state and on the resources of the heralded scheme is still not completely understood. To address this problem, recent state-of-the-art protocols rely heavily on numerical optimization routines \cite{Fldzhyan2021, Fldzhyan2023, Aralov2026}. While heuristic optimization can find high-performing working points, it treats the network as a black box and lacks predictive laws for the fidelity and success probability of state preparation. On the algebraic front, structural properties of photon-number states and their underlying unitary invariants have been characterized through multivariate polynomial factorizations \cite{Kopylov2025} and matrix decompositions, such as the Takagi decomposition for multimode two-photon states \cite{deGliniasty2024}. Moreover, invariant quantities under linear optical evolution have been investigated \cite{Migdal2014,Rodari2025,Yang2025,Draux2025,Parellada2026}. Nevertheless, the analytical connection between these invariants and the relevant quantities for the preparation of arbitrary target states is still largely unexplored.

In this work, we take a step in this direction by deriving analytical results for the fidelity and success probability in the preparation of arbitrary two-photon states with heralded schemes. We first show that the maximum fidelity achievable by passive linear optics is determined by the overlap of the vectors of \textit{Takagi singular values} of the input and target states, i.e., the singular values in the Takagi decomposition of their matrix representations. Building on this result, we study the fidelity-success trade-off both within a given heralded scheme and between schemes with different ancillary resources. To this end, we characterize the \textit{Pareto frontier}, which captures the optimal global relation between target-state fidelity and success probability achievable by each scheme. We show that the overlap law reduces the Pareto frontier of any heralding scheme to an optimization over the Takagi singular values alone. In particular, for schemes with two photons and vacuum ancillary modes, we derive closed-form expressions for the maximum success probability and the Pareto frontier in terms of the Takagi singular values of the target state, while we derive an upper bound on the success probability for schemes with single-photon ancillas. Finally, we discuss how this picture could be extended to target states with more than two photons.

We then test our results on an experimental photonic platform, combining state preparation and full quantum-state tomography on a programmable integrated photonic processor. As a prerequisite, we validate the full preparation-and-reconstruction procedure on our platform. To this end, we apply a tomography procedure based on randomized projective measurements \cite{Banchi2018} and maximum-likelihood reconstruction to ensembles of randomly generated two-photon states accessible through passive linear optics, across Hilbert spaces of increasing dimension. In this regime, the target states are known and preparation succeeds deterministically. Having established the reliability of this pipeline, we then apply the same tomographic toolbox to heralded state-generation schemes capable of producing two-photon states beyond the passive linear-optical orbit. By combining numerical optimization and full reconstruction of heralded states, we systematically explore the achievable state-preparation landscape, also investigating experimentally the trade-off between target-state fidelity and heralding success probability along the theoretical Pareto frontiers.

\section{Background}\label{sec:background}

In this section, we introduce the notation for passive and heralded linear optics used throughout this work, and we define the two figures of merit of heralded state preparation, the fidelity and the success probability, together with the Pareto frontier that describes their trade-off.

\subsection{Passive linear optics and heralded linear optics}

We consider a system of $n$ indistinguishable photons distributed over $m$ optical modes. In the second-quantized picture, the corresponding Hilbert space is the bosonic Fock space
\begin{equation}
\mathcal{H}_{n,m} = \mathrm{span}\big\{ |n_1,\ldots,n_m\rangle : \sum_{i=1}^{m}n_i=n\big\}.
\end{equation}
Passive linear-optical transformations are completely characterized by an $m\times m$ unitary matrix $U\in \mathcal{U}(m)$ describing the evolution of the optical modes. In the Heisenberg picture, the corresponding transformation of the creation operators is
\begin{equation}
a_i^\dagger
\longrightarrow
\sum_{j=1}^{m}
U_{ij} a_j^\dagger,
\end{equation}
which induces the $n$-photon unitary representation $\Gamma_n(U)$ acting on $\mathcal{H}_{n,m}$. Starting from an input Fock state $|\bm{n}\rangle = \ket{n_1, \dots, n_m}$, the output state is therefore
\begin{equation}
\begin{aligned}
&|\psi_{\mathrm{PLO}}\rangle = \Gamma_n(U) |\bm{n}\rangle \\
& =\prod_{i=1}^m \frac{1}{\sqrt{n_i!}}
\left( \sum_{j=1}^m U_{ij}{a}_j^\dagger \right)^{n_i} \left| \bm0 \right\rangle.
\end{aligned}
\end{equation}

Although passive linear optics provides a powerful framework for manipulating multiphoton quantum states, the set of states reachable from a fixed input is generally restricted to a low-dimensional manifold embedded in the full Hilbert space \cite{Migdal2014,Escartin2019,Mamon2025}. Heralding provides a standard strategy to overcome this limitation by introducing ancillary resources together with conditional measurements. In the heralded setting, an enlarged input Fock state $|\bm{n}\rangle \in \mathcal{H}_{n',m'}$ evolves through a linear-optical interferometer described by
$U\in \mathcal{U}(m')$. After the evolution, a projective measurement is performed on a subset of $k$ ancillary modes. Conditioning on the detection of a prescribed Fock pattern
$|\bm{h}\rangle=|h_1,\dots,h_k\rangle$
prepares a quantum state on the remaining $m=m'-k$ data modes.
The resulting (unnormalized) heralded state $|\phi(U,\bm{n},\bm{h})\rangle$ is given by
\begin{equation}
    |\phi(U,\bm{n},\bm{h})\rangle\otimes \ket{\bm{h}} = (\mathbb{I}\otimes {\ket{\bm{h}}}\bra{\bm{h}})
\Gamma_{n'}(U)
|\bm{n}\rangle,
\end{equation}
while the normalized output state is
\begin{equation}
|\psi(U,\bm{n},\bm{h})\rangle = \frac{
|\phi(U,\bm{n},\bm{h})\rangle}{
\sqrt{P_{\mathrm{succ}}(U,\bm{n},\bm{h})}
},
\end{equation}
where
\begin{equation}   \label{eq: P_succ} P_{\mathrm{succ}}(U,\bm{n},\bm{h})=\langle\phi(U,\bm{n},\bm{h})|\phi(U,\bm{n},\bm{h})\rangle\end{equation}
is the heralding success probability.

Unlike passive linear optics, the heralded map is not described by a unitary transformation of the creation operators, owing to the projective measurement and the subsequent renormalization of the state. With vacuum heralding, the data modes undergo a linear but non-unitary transformation of the creation operators (see, e.g., Ref. \cite{Tischler2018}), while heralding on ancillary photons yields transformations that cannot be written as a linear map of the creation operators of the data photons \cite{Scheel2003}. In both cases, quantum states lying outside the passive linear-optical orbit become accessible. 

In the following, we restrict ourselves to input states with at most one photon per mode, $\ket{\bm{n}}=|1^{n'},0^{m'-n'}\rangle$, which is the natural setting for platforms based on single-photon sources, such as the one used in our experiments. Since any permutation of the input modes can be absorbed into $U$, the input state is then fully identified by the total number of input photons $n'$ and the number of modes $m'$ of the interferometer. We therefore denote a heralded scheme by HLO$(n',m',\ket{\bm{h}})$, where $\ket{\bm{h}}$ is the heralding pattern, while passive linear-optical preparation is denoted by PLO. When the scheme is fixed, we simply write $\ket{\psi(U)}$ and $P_{\mathrm{succ}}(U)$.

Throughout this work, we focus on the heralded preparation of two-photon states. Early work already showed that an arbitrary two-photon, two-mode state can be generated using linear optics, a single ancillary mode and post-selection \cite{Aniello2006}. More recently, the problem of determining the resources required to generate arbitrary two-photon states has attracted significant attention. In particular, using a matrix representation of two-photon states and its Takagi factorization, it has been shown that a two-photon state can be prepared with heralding from $n'$ single photons if and only if $n'$ is at least the rank of its matrix, so that arbitrary two-photon states in $m$ modes require $n'=m$ input photons \cite{deGliniasty2024}. Moreover, an explicit constructive protocol demonstrated that arbitrary two-photon states can be prepared without introducing a large number of auxiliary modes, requiring only a single auxiliary mode ($m'=m+1$) together with conditional detection on that mode ($k=1$) \cite{Aralov2026}. These results provide a theoretical framework for understanding the resource requirements of heralded two-photon state preparation and motivate the investigation of the heralded linear-optical protocols presented in this work.

\subsection{Fidelity-success probability trade-off}

Having defined the heralded state and its success probability, we now quantify how close the prepared state is to the desired one. Given a normalized target state $\ket{\psi_{\rm tar}}$, we quantify the quality of the preparation through the state fidelity
\begin{equation}
F(U)=\left|\langle\psi_{\rm tar}|\psi(U)\rangle\right|^2.
\end{equation}
The state-preparation problem can therefore be regarded as a multi-objective optimization over the unitary transformation $U$, with the two competing objectives $P_{\mathrm{succ}}(U)$ and $F(U)$. 

Another relevant figure of merit in the context of quantum information processing is the trace distance, which, for two given (mixed) quantum states $\rho$ and $\sigma$ is defined as
\begin{equation}
D(\rho,\sigma)=\frac{1}{2}\mathrm{Tr}|\rho-\sigma|,
\end{equation}
and quantifies their distinguishability. Since both the target and the ideally prepared states are pure in our setting, the trace distance is directly determined by the fidelity, $D=\sqrt{1-F}$, so that all the analytical results below can be equivalently expressed in terms of the trace distance. For mixed states, such as the experimentally reconstructed ones, the two quantities are related by the Fuchs--van de Graaf inequalities, $1-\sqrt{F}\le D\le\sqrt{1-F}$ \cite{Fuchs1999}.

The heralded architecture naturally introduces a trade-off between fidelity and success probability that is absent in passive linear optics. In the limiting case where the ancillary modes are completely decoupled from the data modes, the heralding measurement succeeds deterministically, $P_{\mathrm{succ}}=1$, and the protocol reduces to ordinary passive linear optics. However, the reachable output space is then restricted to the passive linear-optical orbit, so that an arbitrary target state can generally only be approximated with a maximum fidelity $F_{\mathrm{PLO}}<1$. Conversely, allowing the ancillary modes to interfere with the data modes enlarges the accessible state space and can significantly increase the achievable fidelity, at the price of reducing the heralding success probability. Previous works on heralded state preparation have already employed optimization cost functions involving both fidelity and heralding probability in the search for exact state preparation protocols \cite{Fldzhyan2021, Fldzhyan2023}. Here, however, rather than treating fidelity as a constraint to be saturated, we explicitly explore the continuous trade-off between these two quantities.

To quantify this trade-off within a given heralded scheme, we introduce the Pareto frontier \cite{Miettinen1999}. For a prescribed minimum fidelity $F^*$, it is defined as
\begin{equation}\label{eq:pareto_def}
P_{\mathrm{Pareto}}(F^*)=\max_{U\in \mathcal{U}(m')}
\left\{P_{\mathrm{succ}}(U)\,:\,F(U)\geq F^*\right\}.
\end{equation}
Thus, $P_{\mathrm{Pareto}}(F^*)$ is the largest success probability achievable while maintaining a fidelity of at least $F^*$ with respect to the target state. A point $(F,P)$ on this frontier is Pareto-optimal if no physically accessible configuration can simultaneously achieve a fidelity greater than or equal to $F$ and a success probability greater than or equal to $P$, with at least one of the two inequalities being strict. In particular, we denote by
\begin{equation}
P_0=P_{\mathrm{Pareto}}(1)
\end{equation}
the maximum success probability compatible with exact preparation of the target state.

The Pareto frontier starts at the passive linear-optical limit, since the region $F^*\leq F_{\mathrm{PLO}}$ can be reached without paying the probabilistic cost associated with heralding, whereas the non-trivial part of the Pareto frontier corresponds to fidelities beyond the passive linear-optical limit. Conversely, if the target state cannot be prepared exactly by a given scheme, the frontier ends at the maximum fidelity $F_{\max}<1$ achievable by that scheme.

\section{Heralded preparation of two-photon states}\label{sec:two_photon}

In this section, we focus on two-photon states and introduce the framework used throughout the rest of this work. We first recall that any two-photon state can be described by a complex symmetric matrix, whose Takagi singular values are invariant under passive linear optics and completely characterize the set of states reachable from it. Building on this representation, we then introduce an overlap law, which gives the maximum fidelity between two states connected by passive linear optics in terms of their Takagi singular values. Finally, we show how these tools reduce the Pareto frontier of any heralding scheme to an optimization over the Takagi singular values alone, and apply this reduction to heralding schemes with vacuum ancillas and with single-photon ancillas.

\subsection{Takagi representation and overlap law}

We start from a matrix representation of two-photon states, which makes their transformation under linear optics particularly simple. An arbitrary normalized two-photon state over $m$ modes can be written as
\begin{equation}\label{eq: 2photon}
|\psi\rangle = \frac{1}{\sqrt{2}} \sum_{i,j=1}^m B_{ij} \, a_i^\dagger a_j^\dagger |\bm0\rangle,
\end{equation}
where $B$ is a complex symmetric $m\times m$ matrix, $B=B^T$, normalized as $\operatorname{Tr}(B^\dagger B)=1$. For instance, for $m=2$ a generic state
\begin{equation}
|\psi\rangle = c_{20}|2,0\rangle + c_{02}|0,2\rangle + c_{11}|1,1\rangle,
\end{equation}
with $|c_{20}|^2 + |c_{02}|^2 + |c_{11}|^2 = 1$, corresponds to
\begin{equation}
B = \begin{pmatrix} c_{20} & c_{11}/\sqrt{2} \\ c_{11}/\sqrt{2} & c_{02} \end{pmatrix}.
\end{equation}
By Takagi's factorization, any complex symmetric matrix can be decomposed as
\begin{equation}
B = V \Lambda_{\bm{t}} V^T, \qquad \Lambda_{\bm{t}}=\operatorname{diag}(t_1,\dots,t_m),
\end{equation}
where $V\in\mathcal{U}(m)$ and $t_1\geq t_2\geq\dots\geq t_m\geq0$ are the Takagi singular values \cite{deGliniasty2024}. The normalization condition translates to $\sum_i t_i^2=1$. Under a passive linear-optical transformation $U\in\mathcal{U}(m)$, the creation operators transform as $a_i^\dagger \to \sum_j U_{ij} a_j^\dagger$, mapping $B\to U^TBU$. The Takagi vector $\bm{t}=(t_1,\dots,t_m)$ is therefore invariant under passive linear optics, as already noted, for example, in Ref.\ \cite{Draux2025}. Conversely, two states with the same Takagi vector, $B_1=V\Lambda_{\bm{t}}V^T$ and $B_2=W\Lambda_{\bm{t}}W^T$, are always connected by the passive transformation $U=V^*W^T$, since $U^TB_1U=W\Lambda_{\bm{t}}W^T=B_2$. For two-photon states, the Takagi vector therefore completely characterizes the passive linear-optical orbit of the state.

A first consequence of the Takagi representation concerns the maximum fidelity between two two-photon states connected by passive linear optics. The maximum fidelity between an input state with Takagi vector $\bm{s}$ and a target state with Takagi vector $\bm{t}$ is governed by the following overlap law:
\begin{equation}\label{eq:overlap_law}
    \max_{U\in\mathcal{U}(m)}F(U) = \left( \bm{s} \cdot \bm{t} \right)^2 = \left( \sum_{i=1}^{m} s_i t_i \right)^2.
\end{equation}
The maximum is attained by the passive transformation that aligns the Takagi bases of the two states. The proof is given in Appendix~\ref{app:overlap}.

In particular, applying the overlap law to a Fock input state yields the passive linear-optical limit $F_{\rm PLO}$, one of the extremes of the Pareto frontier. For an input state of the form $|1,1,0,\dots,0\rangle$, the two nonzero Takagi singular values are equal, yielding $\bm{s} = \left(\frac{1}{\sqrt{2}}, \frac{1}{\sqrt{2}}, 0, \dots, 0\right)$, and therefore
\begin{equation}\label{eq:F_PLO}
    F_{\rm PLO} = \frac{(t_1 + t_2)^2}{2}.
\end{equation}

\subsection{Reduction of the Pareto frontier to Takagi invariants}\label{sec:reduction}

The overlap law also allows the global optimization to be reduced to the Takagi invariants. Consider a heralding scheme with a fixed ancillary configuration, and let $P_0(\bm{s})$ denote the maximum success probability with which a two-photon state with Takagi vector $\bm{s}$ can be prepared exactly, so that $P_0=P_0(\bm t)$ for the target state. Since any passive transformation acting on the data modes after the heralding measurement leaves the success probability unchanged, $P_0(\bm{s})$ depends only on $\bm{s}$ and not on the Takagi basis of the prepared state. Moreover, by Eq.~\eqref{eq:overlap_law}, a prepared state with Takagi vector $\bm{s}$ reaches at most a fidelity $(\bm{s}\cdot\bm{t})^2$ with the target, and this value is attained by aligning its Takagi basis with that of the target. The Pareto frontier therefore reduces to an optimization over the Takagi vector alone,
\begin{equation}\label{eq:pareto_reduction}
P_{\rm Pareto}(F^*)=\max_{\bm{s}}\left\{P_0(\bm{s})\,:\,(\bm{s}\cdot\bm{t})^2\geq F^*\right\}.
\end{equation}
This reduction holds for any heralding scheme. All the details of the scheme enter only through $P_0(\bm{s})$, while the target state enters only through the overlap constraint. Moreover, Takagi vectors that cannot be prepared by the scheme are naturally accounted for by setting $P_0(\bm{s})=0$.

\subsection{Two-photon state preparation with vacuum heralding}\label{sec:vacuum}

We now apply this reduction to the simplest heralding scheme, in which no additional photons are used and all the ancillary modes are heralded in the vacuum. Specifically, we consider two photons injected into an interferometer with $m$ data modes and $k\geq1$ ancillary modes, with heralding on the vacuum in all the ancillary modes, i.e., the scheme HLO$(2,m+k,\ket{0}^{\otimes k})$. The heralding induces an effective (generally non-unitary) transformation $A$ on the data modes, given by the $2\times m$ block of $U$ connecting the two input modes to the data modes, under which $a_i^\dagger \to \sum_j A_{ij} a_j^\dagger$. For the input state $|1,1\rangle = a_1^\dagger a_2^\dagger |\bm0\rangle$, the unnormalized heralded state is described by
\begin{equation}\label{eq:vacuum_structure}
B_{\rm out} = A^T B_{\rm in} A,
\qquad
B_{\rm in} = \frac{1}{\sqrt{2}} \begin{pmatrix} 0 & 1 \\ 1 & 0 \end{pmatrix},
\end{equation}
and the success probability is $P_{\rm succ}=\operatorname{Tr}(B_{\rm out}^\dagger B_{\rm out})$. Since $B_{\rm in}$ has rank two, $B_{\rm out}$ has at most two nonzero Takagi singular values. Therefore, only states with Takagi vector $\bm s=(s_1,s_2,0,\dots,0)$ can be prepared exactly, while $P_0(\bm s)=0$ for all the others. For these states, the maximum success probability is
\begin{equation}\label{eq:P0_vacuum}
P_0(\bm s)=\frac{1}{2s_1^2},
\end{equation}
independently of $m$ and $k$. This value follows from the fact that $A$ is a submatrix of a unitary matrix, so that its largest singular value is at most one, and it is attained with a single ancillary mode (see Appendix~\ref{app:vacuum}). In particular, the relevant change in resources is from $k=0$, corresponding to passive linear optics, to $k=1$, while additional vacuum ancillas do not increase the success probability.

For a generic target state in $m\geq3$ modes, we have $t_3>0$ and exact preparation is not possible. By the overlap law, only the first two Takagi singular values of the target contribute to the fidelity, and the maximum fidelity reachable by the scheme is
\begin{equation}\label{eq:Fmax_vacuum}
F_{\max}=t_1^2+t_2^2\equiv \eta^2,
\end{equation}
obtained by preparing the projected state, i.e., the best rank-two approximation of the target, with normalized Takagi vector
\begin{equation}
\bm t'=\left(\frac{t_1}{\eta},\frac{t_2}{\eta},0,\dots,0\right).
\end{equation}
Combining Eqs.~\eqref{eq:pareto_reduction} and~\eqref{eq:P0_vacuum}, the Pareto frontier takes the closed form
\begin{equation}\label{eq:Pareto_vacuum}
P_{\rm Pareto}(F^*)=\frac{\eta^4}{2\left(t_1\sqrt{F^*}-t_2\sqrt{\eta^2-F^*}\right)^2},
\end{equation}
valid for $F_{\rm PLO}\leq F^*\leq \eta^2$, while $P_{\rm Pareto}=1$ for $F^*\leq F_{\rm PLO}$. This analytical expression is obtained by choosing the most balanced Takagi vector compatible with the fidelity constraint, since $P_0$ increases as $s_1$ decreases (see Appendix~\ref{app:vacuum}). The frontier extends from the passive linear-optical limit $F_{\rm PLO}=(t_1+t_2)^2/2$, where $P_{\rm Pareto}=1$, to the maximum fidelity $F_{\max}$, reached with probability
\begin{equation}\label{eq:P_Fmax_vacuum}
P_{\rm Pareto}(F_{\max})=\frac{\eta^2}{2t_1^2}.
\end{equation}

For $m=2$, the target state always has rank at most two, so that $\eta=1$ and $F_{\max}=1$. In this case, HLO$(2,3,\ket{0})$ allows the exact preparation of arbitrary two-photon, two-mode states \cite{Aniello2006,deGliniasty2024,Aralov2026}, with maximum success probability
\begin{equation}\label{eq:P0_2p2m}
P_0=\frac{1}{2t_1^2},
\end{equation}
while the full Pareto frontier is given by Eq.~\eqref{eq:Pareto_vacuum} with $\eta=1$.
For $m\geq3$, instead, the frontier of vacuum heralding ends at $F_{\max}<1$. Different heralding schemes may therefore lead to different Pareto frontiers, some of which do not reach unit fidelity. The optimal trade-off for a given set of available resources should then be described by the envelope of the corresponding Pareto frontiers, as we show in Sec.~\ref{sec:experiment} for two-photon, three-mode target states.

\subsection{Two-photon state preparation with single-photon ancillas}\label{sec:photonic}

With two input photons, heralding on the vacuum only gives access to states of Takagi rank at most two. Target states of higher rank therefore require additional input photons, which are then detected in the ancillary modes \cite{deGliniasty2024,Aralov2026}. In these cases, deriving analytical results becomes more difficult, since the heralded amplitudes involve permanents of submatrices of $U$. Nevertheless, the matrix structure of two-photon states still allows general statements. Following Ref. \cite{deGliniasty2024}, for $n'$ input photons and a heralding pattern with $n'-2$ photons, the unnormalized heralded state can be written as
\begin{equation}\label{eq:photonic_structure}
B_{\rm out} = A^T M A,
\end{equation}
where $A\in\mathbb C^{n'\times m}$ is the block of $U$ connecting the occupied input modes to the data modes, and $M$ is a symmetric $n'\times n'$ matrix whose entries are permanents of the amplitudes towards the ancillary modes where photons are detected (Appendix~\ref{app:photonic}). For $n'=2$ and vacuum heralding, $M=B_{\rm in}$ and Eq.~\eqref{eq:vacuum_structure} is recovered. Since $\operatorname{rank}B_{\rm out}\le n'$, a target state with $m$ nonzero Takagi singular values can only be prepared if $n'\geq m$, which is the necessary condition of Ref. \cite{deGliniasty2024}.

As discussed in Sec.~\ref{sec:reduction}, the maximum success probability $P_0(\bm s)$ depends only on the Takagi vector, i.e., on invariants of passive linear optics, even when it is not known in closed form. Moreover, when the number of input photons equals the number of data modes, $n'=m$, we show that the determinant of Eq.~\eqref{eq:photonic_structure} yields a general upper bound on $P_0(\bm s)$ in terms of the product $s_1\cdots s_m$. The explicit form of the bound and its derivation are reported in Appendix~\ref{app:photonic}.

\section{Experimental implementation on a photonic platform}\label{sec:experiment}

In this section, we test the preparation of arbitrary two-photon states on an integrated photonic platform. We first describe the experimental setup and report a benchmark of the tomographic reconstruction on states generated by passive linear optics. We then compare passive and heralded preparation schemes on the same sets of random target states. Finally, we investigate the fidelity-success probability trade-off, examining the Pareto frontiers of different heralding schemes.

\begin{figure*}[ht!]
    \centering
    \includegraphics[width=0.95\linewidth]{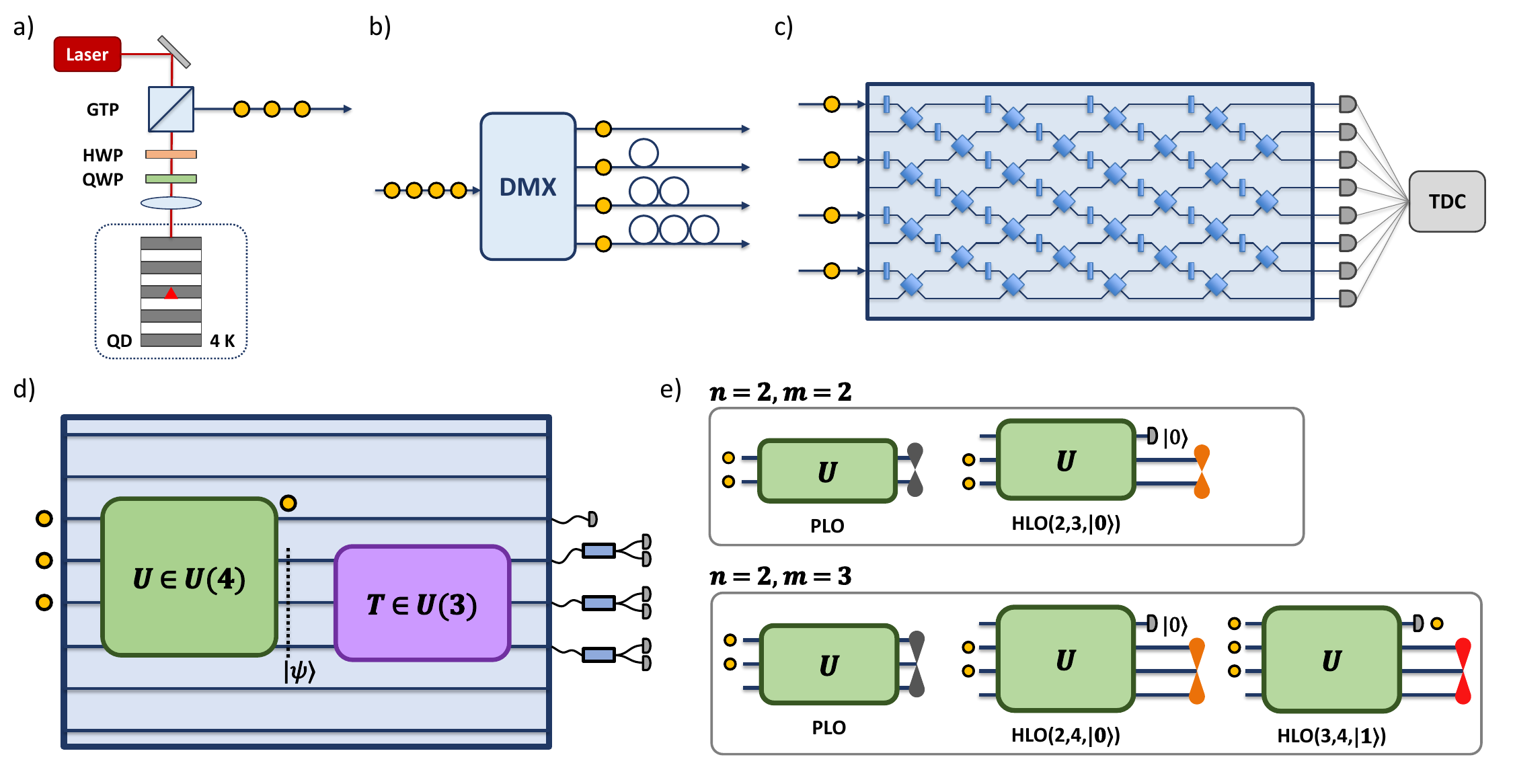}
    \caption{\textbf{Experimental hybrid photonic platform and state-preparation schemes.} (a-c) Experimental hybrid photonic platform: the QOLOSSUS machine. (a) Resonant excitation of a quantum dot in a cross-polarized configuration, with residual pump suppression provided by a Glan--Thompson polarizer and polarization compensation optics (HWP and QWP). (b) Active time-to-space demultiplexing of the emitted single-photon stream into a fixed number of spatial modes, enabling the generation of multiphoton states with up to $n=4$ photons. (c) Interfacing of the demultiplexed source with a fully programmable eight-mode photonic integrated circuit implementing both linear state preparation via Haar-random transformations and the tomographic operators used to reconstruct the associated density matrix. Output photons are detected by superconducting nanowire detectors connected to a time-to-digital converter that records $n$-fold coincidence events. (d) Implementation of state preparation and full quantum-state tomography on the eight-mode integrated photonic processor with pseudo photon-number-resolving detection, shown for HLO$(3,4,\ket{1})$. Three photons evolve through a four-mode interferometer $U \in \mathcal{U}(4)$, and the two-photon, three-mode state $\ket{\psi}$ is obtained by conditioning on the detection of a single photon in the auxiliary mode. The three data modes are then analyzed via tomography using Haar-random unitaries $T \in \mathcal{U}(3)$. Light-blue rectangles denote in-fiber 50/50 beam splitters. (e) Simplified schemes of the state-preparation protocols investigated in this work, for two-photon target states in two modes (top) and three modes (bottom). Yellow circles denote input photons. Detectors on the auxiliary mode indicate the heralding outcome, either the vacuum $\ket{0}$ or a single photon. In the PLO schemes, $U$ acts only on the data modes. In the experiments, the heralding of the vacuum is implemented via post-selection. Abbreviations: GTP, Glan--Thompson polarizer; HWP, half-wave plate; QWP, quarter-wave plate; TDC, time-to-digital converter; DMX, demultiplexer.}
    \label{fig:exp-apparatus}
\end{figure*}

\subsection{Experimental setup}

To implement the state-preparation and tomography protocols, we employ a hybrid photonic architecture, the QOLOSSUS machine, tailored to experiments with indistinguishable single photons. The complete experimental workflow, including state preparation from a single-photon source, demultiplexing, photonic processing, and detection, is shown in Fig.~\ref{fig:exp-apparatus} (a-c).

The stream of single photons, emitted by quantum-dot single-photon sources \cite{Senellart2017, Heindel2023}, is processed by a time-to-spatial demultiplexer to obtain a stream of multi-photon states. Linear optical evolution is obtained within an eight-mode fully reconfigurable photonic integrated circuit (PIC). The PIC is used both to prepare the quantum states and to implement the tomographic operators. As shown in Fig.~\ref{fig:exp-apparatus} (d), the overall unitary transformation implemented on the programmable photonic circuit then comprises both state preparation and the tomographic operation, with the unitary transformations required for both stages programmed using the Clements decomposition algorithm \cite{Clements2016}. To achieve photon counting without photon-number-resolving (PNR) detectors, a probabilistic pseudo-PNR scheme is employed, where a ramification obtained via 50/50 in-fiber beam splitters is added at the output modes to probabilistically resolve bunching events with threshold detectors, allowing us to sample the whole probability distribution on the output space for a given setting. 

To provide a quantitative assessment of the experimental error introduced by our experimental implementation, including contributions arising from partial photon distinguishability, we evaluate the total variation distance $\mathrm{TVD}=\frac{1}{2}\sum_{\bm{x}}|P_{\rm exp}(\bm{x})-P_{\rm th}(\bm{x})|$, where $P_{\rm exp}$ and $P_{\rm th}$ are the measured and expected output distributions, for each state and for each tomography operator. Further details on the source, the photonic circuit, the pseudo-PNR detection scheme, and the data analysis procedure are reported in Appendix~\ref{app:experimental}.

\subsection{Tomography benchmark}

Before addressing heralded state preparation, we benchmark the full preparation-and-reconstruction pipeline on our platform, with reconstruction based on randomized projective measurements and maximum-likelihood (MaxLik) estimation (see Appendix~\ref{app:tomography} for details). We consider bosonic quantum states of two photons, with the number of modes ranging from $m=2$ to $m=5$. The target states are generated by sampling Haar-random unitaries $U\in\mathcal{U}(m)$ acting on the optical modes. Since state preparation is restricted to passive linear optics, the resulting ensemble spans the unitary orbit induced by linear-optical transformations in Fock space \cite{Mamon2025}. For every output state, we perform MaxLik reconstruction from the experimental data and evaluate the fidelity with respect to the corresponding target state. 

As a complementary measure of the overall quality of the experimental implementation, we also evaluate $1-\mathrm{TVD}$ for each tomographic setting. The average reconstruction fidelity decreases from $0.904\pm0.037$ for $m=2$ to $0.807\pm0.042$ for $m=5$, and the average $1-\mathrm{TVD}$ from $0.940\pm0.033$ to $0.858\pm0.049$. The full results, including the distributions of the reconstruction fidelities and of $1-\mathrm{TVD}$, are reported in Appendix~\ref{app:tomography}, together with the details of the tomographic protocol.

\subsection{Heralded state preparation}

Having validated the tomographic procedure, we next apply it to the characterization of heralded state preparation beyond the passive linear-optical orbit. In all the experiments presented below, the prepared states are reconstructed using the same tomographic settings adopted in the benchmark, acting on the data modes only. 

\begin{figure*}[ht!]
    \centering
    \includegraphics[width=0.92\linewidth]{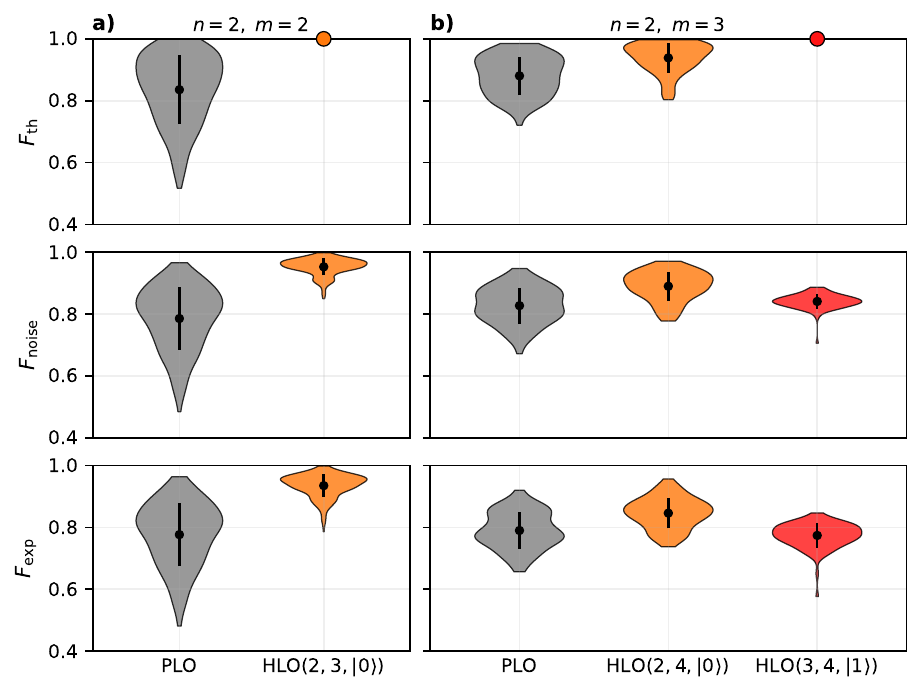}
    \caption{\textbf{Passive and heralded preparation of random target states.} Top: distributions of the theoretical fidelity $F_{\mathrm{th}}$ between the target state and the state ideally prepared by each optimized scheme. For HLO$(2,3,\ket{0})$ and HLO$(3,4,\ket{1})$, which allow exact state preparation, $F_{\mathrm{th}}=1$ for all target states (dots). Middle: distributions of the fidelity $F_{\mathrm{noise}}$ between the target state and the state predicted by a noise model of the experimental apparatus, accounting for partial photon distinguishability and multi-photon emission. Bottom: distributions of the experimental fidelity $F_{\mathrm{exp}}$ between the reconstructed and target states. (a) PLO and HLO$(2,3,\ket{0})$, on an ensemble of $300$ random target states. (b) PLO, HLO$(2,4,\ket{0})$, and HLO$(3,4,\ket{1})$, on an ensemble of $100$ random target states. In both cases the target states are sampled randomly from the full two-photon Hilbert space and are therefore generically inaccessible through passive linear optics. Black markers and bars indicate the mean and standard deviation over the ensemble of target states.}
    \label{fig:resultsNL}
\end{figure*}

First, we consider the minimal protocol for preparing arbitrary two-photon states in two modes using a three-mode interferometer and conditioning on the auxiliary mode remaining in the vacuum state, $\ket{\bm{h}}=\ket{0}$, i.e., HLO$(2,3,\ket{0})$. According to Refs. \cite{Aniello2006,deGliniasty2024,Aralov2026} and Sec.~\ref{sec:vacuum}, this constitutes the minimal resource configuration allowing arbitrary state preparation in this setting. In our experiments, heralding is implemented via post-selection on the coincidence events compatible with the heralding pattern (see Appendix~\ref{app:experimental}). For each randomly generated target state, the corresponding state-preparation interferometer is obtained by numerical optimization over the unitary group $\mathcal{U}(3)$, using Riemannian optimization \cite{Yao2024, Parellada2026B} or standard gradient-based optimizers. We adopt the same numerical approach for all the schemes, including those for which no closed-form solution is available, and use the analytical results of Sec.~\ref{sec:two_photon} as a consistency check. Two optimization strategies are considered. In the first, the three-mode interferometer is optimized to maximize the fidelity with the target state under the vacuum-conditioning protocol. In the second, the optimization is restricted to passive linear optics by considering only the two-mode interferometer acting on the target modes. This provides the optimal passive linear-optical approximation to the same target state, enabling a direct comparison between the conditional and passive protocols. In both cases, the numerically optimized fidelities agree with the predictions of Sec.~\ref{sec:two_photon}, namely $F_{\rm th}=1$ for HLO$(2,3,\ket{0})$ and $F_{\rm th}=F_{\rm PLO}$ of Eq.~\eqref{eq:F_PLO} for PLO. The target states are sampled randomly from the full two-photon Hilbert space and are therefore generically outside the passive linear-optical orbit. For an ensemble of $300$ random target states, we obtain an average reconstruction fidelity of $0.935\pm0.037$, while the corresponding average value of $1-\mathrm{TVD}$ over all tomography settings is $0.958\pm0.027$, as reported in Table~\ref{tab:nl-results} and Fig.~\ref{fig:resultsNL}-(a). For comparison, Fig.~\ref{fig:resultsNL}-(a) also reports the corresponding optimal passive linear-optical approximation, for which an average reconstruction fidelity of $0.78\pm0.10$ is obtained. The top panel of Fig.~\ref{fig:resultsNL}-(a) shows the corresponding theoretical fidelities $F_{\mathrm{th}}$: the optimal passive approximation is limited already in the ideal case, whereas HLO$(2,3,\ket{0})$ ideally prepares every target state exactly. The observed improvement highlights the advantage enabled by the conditional protocol. To complement the ensemble averages, we also compare the experimental fidelities with the passive linear-optical limit state by state. Taking into account the Poissonian uncertainties on the measured counts, $F_{\mathrm{exp}}$ exceeds $F_{\rm PLO}$, i.e., the maximum fidelity achievable by passive linear optics even in the ideal case, by more than three standard deviations for $213$ of the $300$ target states prepared with HLO$(2,3,\ket{0})$.

\begin{table*}[ht!]
\centering
\begin{tabular}{||cc||c|c|c|c|c|c||}
\hline
$n$ & $m$ & $\#$ States & Scheme & $1-\mathrm{TVD}$ & $F_{\mathrm{th}}$ & $F_{\mathrm{exp}}$ & $N_{3\sigma}$ \\
\hline
\multirow{2}{*}{$2$} & \multirow{2}{*}{$2$} & \multirow{2}{*}{$300$} & PLO                & $0.957\pm0.024$ & $0.836\pm0.111$ & $0.776\pm0.102$ & - \\
                     &                      &                        & HLO$(2,3,\ket{0})$ & $0.958\pm0.027$ & $1$             & $0.935\pm0.037$ & $213$ ($71\%$) \\
\hline
\multirow{3}{*}{$2$} & \multirow{3}{*}{$3$} & \multirow{3}{*}{$100$} & PLO                & $0.918\pm0.037$ & $0.880\pm0.062$ & $0.790\pm0.059$ & - \\
                     &                      &                        & HLO$(2,4,\ket{0})$ & $0.918\pm0.038$ & $0.939\pm0.048$ & $0.846\pm0.049$ & $24$ ($24\%$) \\
                     &                      &                        & HLO$(3,4,\ket{1})$ & $0.886\pm0.042$ & $1$             & $0.774\pm0.039$ & $4$ ($4\%$) \\
\hline
\end{tabular}
\caption{\textbf{Summary of passive and heralded preparation of random target states.} The target states are random two-photon states, generically outside the passive linear-optical orbit. For each $m$, all schemes share the same set of target states. The $1-\mathrm{TVD}$ values correspond to averages over all tomographic configurations. $F_{\mathrm{th}}$ is the fidelity between the target state and the state ideally prepared by each scheme, equal to $1$ for the schemes allowing exact state preparation. $F_{\mathrm{exp}}$ is the fidelity between the experimentally reconstructed and target states. $N_{3\sigma}$ is the number of target states for which $F_{\mathrm{exp}}$ exceeds $F_{\rm PLO}$ by more than three standard deviations, estimated by Monte Carlo resampling of the measured counts with Poissonian statistics.}
\label{tab:nl-results}
\end{table*}

\begin{figure*}[ht!]
    \centering
    \includegraphics[width=0.98\linewidth]{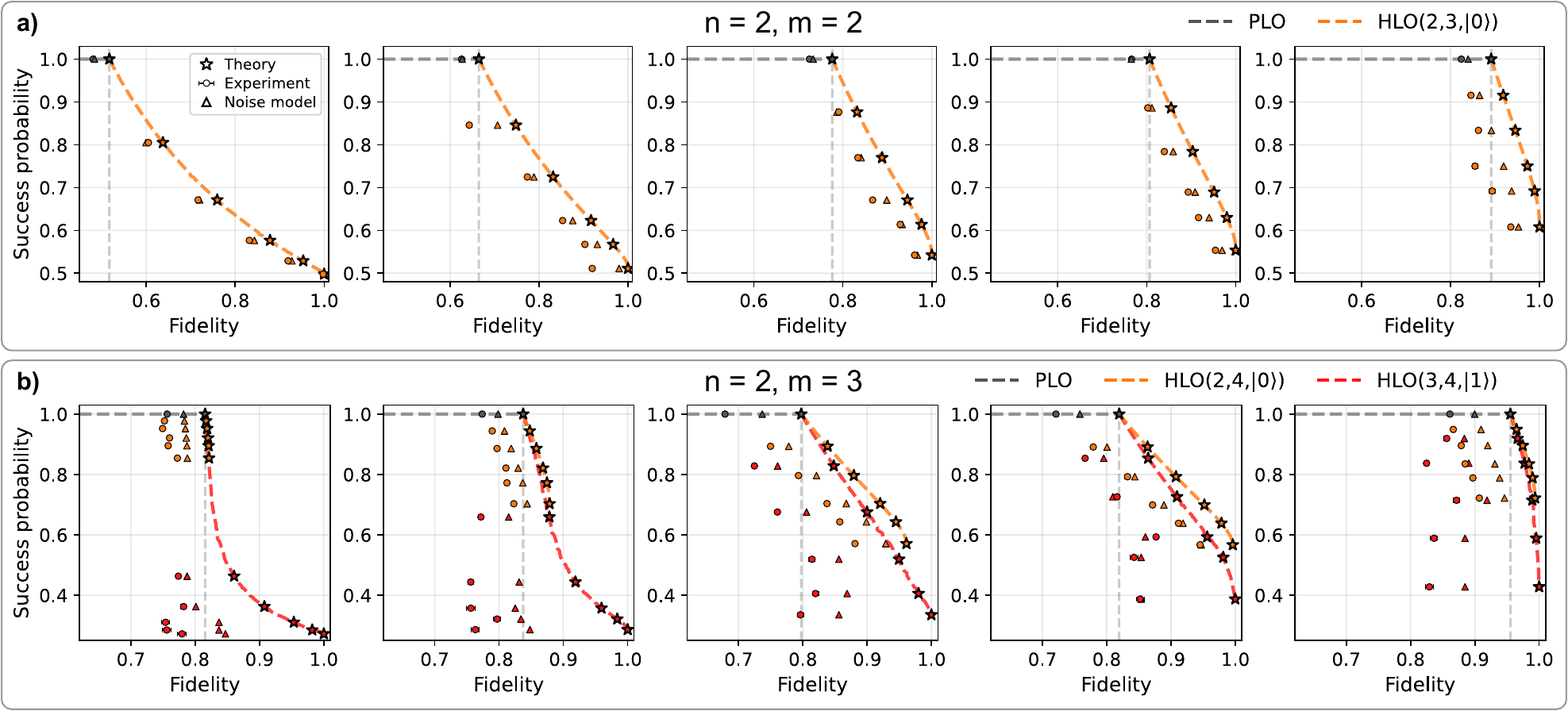}
    \caption{\textbf{Fidelity-success probability trade-off in heralded state preparation.} Pareto frontiers for five representative target states. (a) Two-photon, two-mode output states, HLO$(2,3,\ket{0})$. (b) Two-photon, three-mode output states, HLO$(2,4,\ket{0})$ and HLO$(3,4,\ket{1})$ on the same five target states. Colors identify the preparation scheme. The PLO point at unit success probability (gray) is common to all schemes acting on the same target state. Dashed curves denote the theoretical Pareto frontiers obtained by maximizing the success probability under increasing fidelity constraints. For HLO$(2,4,\ket{0})$ the frontier ends at the maximum fidelity reachable by this scheme, which is lower than one. Star markers indicate the selected theoretical operating points. Circles show the experimentally reconstructed fidelities with respect to the ideal target states, with error bars obtained by propagating Poissonian uncertainties in the measured coincidence counts. Triangles show the fidelities predicted by a noise model of the experimental apparatus, accounting for partial photon distinguishability and multi-photon emission. For both sets of markers, the success-probability coordinate is calculated for the corresponding optimized ideal circuit rather than measured independently.}
    \label{fig:resultsB}
\end{figure*}

We then extend the analysis to two-photon target states in three modes, comparing three preparation schemes on the same ensemble of $100$ random target states. The first is passive linear optics from the input state $\ket{1,1,0}$. The second, HLO$(2,4,\ket{0})$, employs a four-mode interferometer with two input photons and conditions on the vacuum in the auxiliary mode. Since arbitrary two-photon states in three modes require at least three input photons \cite{deGliniasty2024}, this scheme cannot prepare every target state exactly. As shown in Sec.~\ref{sec:vacuum}, its maximum fidelity is $F_{\max}=t_1^2+t_2^2$, obtained by preparing the best rank-two approximation of the target state. Nevertheless, it extends the set of preparable states beyond those accessible through passive linear optics. The third, HLO$(3,4,\ket{1})$, adds an ancillary photon and conditions on the detection of a single photon in the auxiliary mode, which is sufficient for the exact preparation of arbitrary target states \cite{deGliniasty2024,Aralov2026}. For each scheme and target state, the interferometer is obtained by maximizing the fidelity with the target state through the same numerical optimization. The results are summarized in Table~\ref{tab:nl-results} and Fig.~\ref{fig:resultsNL}-(b). The highest average experimental fidelity, $0.846\pm0.049$, is obtained with HLO$(2,4,\ket{0})$, compared with $0.790\pm0.059$ for PLO. In contrast, HLO$(3,4,\ket{1})$, which in principle allows exact state preparation, yields the lowest average fidelity, $0.774\pm0.039$, together with a lower $1-\mathrm{TVD}$, suggesting a larger impact of experimental imperfections in the three-photon configuration. The same state-by-state comparison gives $F_{\mathrm{exp}}>F_{\rm PLO}$ by more than three standard deviations for $24$ target states with HLO$(2,4,\ket{0})$ and for $4$ with HLO$(3,4,\ket{1})$. For HLO$(2,4,\ket{0})$, the margin over passive linear optics is already small in the ideal case, as from Eqs.~\eqref{eq:F_PLO} and~\eqref{eq:Fmax_vacuum} one has $F_{\max}-F_{\rm PLO}=(t_1-t_2)^2/2$, whereas for HLO$(3,4,\ket{1})$, which ideally reaches unit fidelity, the small number of such states is due to the experimental imperfections mentioned above.

To compare each scheme with its ideal performance, Table~\ref{tab:nl-results} and the top panels of Fig.~\ref{fig:resultsNL} also report the theoretical fidelity $F_{\mathrm{th}}$ between the target state and the state ideally prepared by each optimized scheme. In the three-mode case, PLO and HLO$(2,4,\ket{0})$ do not reach unit fidelity even ideally, in agreement with Eqs.~\eqref{eq:F_PLO} and~\eqref{eq:Fmax_vacuum}. For HLO$(3,4,\ket{1})$, for which $F_{\mathrm{th}}=1$, the difference between the ideal and experimental fidelities is larger than for the other two schemes. To investigate the origin of the gap between ideal and experimental fidelities, we simulated each experiment with a noise model of the apparatus accounting for partial photon distinguishability and multi-photon emission (see Appendix~\ref{app:experimental}). The simulated output distributions are processed with the same tomographic reconstruction as the experimental data, yielding the fidelities $F_{\mathrm{noise}}$ shown in the middle panels of Fig.~\ref{fig:resultsNL}. For $n=2$, $m=2$, the noise model accounts for most of the difference between theoretical and experimental fidelities. For $n=2$, $m=3$, the model already reproduces the inversion between the two conditional schemes observed in the experiment. HLO$(3,4,\ket{1})$ drops from $F_{\mathrm{th}}=1$ to an average $F_{\mathrm{noise}}=0.841$, below HLO$(2,4,\ket{0})$, which reaches an average of $0.890$. A residual gap between $F_{\mathrm{noise}}$ and $F_{\mathrm{exp}}$ remains for all three schemes, suggesting additional sources of imperfection not included in the model.

So far, the conditional schemes have been operated at the point of maximum fidelity with the target state, which for HLO$(2,3,\ket{0})$ and HLO$(3,4,\ket{1})$ corresponds, ideally, to exact state preparation. This choice, however, does not come for free: reaching states beyond the passive linear-optical orbit requires the ancillary resources to interfere with the data modes, and the conditioning on the heralding outcome then succeeds only with a probability $P_{\mathrm{succ}}<1$. In practical applications, where the preparation rate can be as relevant as the quality of the prepared state, exact preparation is therefore not necessarily the optimal operating point. A modest reduction in the target fidelity may instead lead to a substantial gain in success probability. In the following subsection, we explore this trade-off.

\subsection{Investigation of the fidelity-success probability trade-off}

We now investigate the trade-off between preparation fidelity and success probability for the three conditional schemes, HLO$(2,3,\ket{0})$, HLO$(2,4,\ket{0})$ and HLO$(3,4,\ket{1})$. Rather than considering only the optimal solution achieving unit fidelity, we characterize the complete set of optimal operating points describing the trade-off between preparation fidelity and heralding success probability. To this end, we numerically construct the corresponding Pareto frontier of Eq.~\eqref{eq:pareto_def}, which provides a general approach applicable to any heralding scheme, including HLO$(3,4,\ket{1})$, for which no closed form is available. To do this, for a given target state, we maximize the preparation success probability under a sequence of increasing fidelity constraints. The target fidelities are uniformly sampled between the passive linear-optical limit $F_{\mathrm{PLO}}$, corresponding to the optimal fidelity achievable without conditional measurements (and therefore unit success probability), and perfect state preparation, $F=1$. Repeating the optimization for the entire set of fidelity constraints yields the Pareto frontier, describing the optimal success probability achievable for every target fidelity. For the vacuum-heralded schemes, the resulting frontiers coincide with the closed form of Eq.~\eqref{eq:Pareto_vacuum}, which provides an independent check of the numerical optimization, while for HLO$(3,4,\ket{1})$ no such check is available and the optimality of the numerical frontiers is not guaranteed. From each Pareto frontier we then select a discrete set of representative points according to
\begin{equation}
\label{eq:F_alpha}
F^*=F_{\mathrm{PLO}}+\alpha\left(1-F_{\mathrm{PLO}}\right),
\end{equation}
where $\alpha\in\{0.25,0.50,0.75,0.90,1.00\}$.
This parametrization provides a set of representative operating points between the passive linear-optical limit ($\alpha=0$) and exact state preparation ($\alpha=1$) for the experimental implementation. For HLO$(2,4,\ket{0})$, which cannot reach unit fidelity, the frontier extends up to the maximum fidelity $F_{\max}=t_1^2+t_2^2<1$ achievable by this scheme, and $1$ is replaced by $F_{\max}$ in Eq.~\eqref{eq:F_alpha}.

The experimentally characterized frontiers for five randomly sampled target states of the HLO$(2,3,\ket{0})$ protocol, selected so as to exhibit Pareto frontiers of different shapes, are reported in Fig.~\ref{fig:resultsB}-(a). Dashed curves denote the theoretical Pareto frontiers, while the star markers identify the selected operating points. The corresponding experimentally reconstructed fidelities are shown as circular markers, evaluated with respect to the ideal target states. Triangular markers report the fidelities predicted by the noise model introduced above. For both sets of markers, the success-probability coordinate is calculated for the corresponding optimized ideal circuit rather than measured independently. Note that for this protocol the noise-model predictions are close to the experimental points.

We performed the same analysis for two-photon, three-mode target states, comparing the HLO$(2,4,\ket{0})$ and HLO$(3,4,\ket{1})$ schemes on a common set of five random target states, as reported in Fig.~\ref{fig:resultsB}-(b). For HLO$(3,4,\ket{1})$, the experimental fidelities remain below the theoretical operating points, and their increase along the frontier is limited compared with the ideal case. Interestingly, the scheme allowing exact state preparation does not necessarily provide the best trade-off. Even in theory, for the fidelities reachable by both schemes, HLO$(2,4,\ket{0})$ can reach a higher success probability than HLO$(3,4,\ket{1})$. Indeed, vacuum heralding can only prepare rank-two states, neglecting the third Takagi singular value of the target, but potentially with a higher success probability. Instead, the single-photon ancilla gives access to the third Takagi singular value, at the cost of a potentially lower success probability. When the required fidelity can be reached without it, giving up the third singular value can therefore be advantageous. This advantage is even more evident for the experimentally reconstructed fidelities, for which the operating points with the best trade-off between fidelity and success probability are almost always obtained with HLO$(2,4,\ket{0})$.

\section{Conclusion}

In this work, we studied the heralded preparation of two-photon states, combining analytical results with experiments on an integrated photonic platform.

On the theoretical side, we showed that the Takagi singular values of two-photon states determine the maximum achievable fidelity and success probability, as well as the optimal trade-off between them. An overlap law between Takagi singular values gives the maximum fidelity achievable by passive linear optics and reduces the Pareto frontier of any heralding scheme to an optimization over the Takagi singular values alone. For heralding with vacuum ancillas, we derived closed-form expressions for the maximum success probability and for the Pareto frontier, while for schemes with single-photon ancillas we obtained an upper bound on the success probability.

On the experimental side, we implemented a framework for the characterization of conditional photonic state preparation based on full quantum-state tomography. After benchmarking the tomography protocol on random states generated within passive linear optics, we applied it to conditional architectures capable of preparing two-photon states beyond the passive linear-optical manifold, in two and three modes. In the three-mode case, the highest experimental fidelity is obtained with a two-photon vacuum-conditioned scheme rather than with the three-photon scheme, which in principle allows the exact preparation of arbitrary target states, showing the limitation arising from noise and experimental imperfections. A noise model including partial photon distinguishability and multi-photon emission already reproduces the lower fidelity of the three-photon scheme compared with the two-photon one, while the residual gap with the experimental fidelities points to additional sources of imperfection. Moreover, we also experimentally investigated the trade-off between preparation fidelity and success probability, measuring the prepared states at representative operating points along the theoretical Pareto frontiers. In the three-mode case, already in theory, the vacuum-heralded scheme can reach a higher success probability than the three-photon scheme for fidelity values reachable by both. This effect is accentuated in the experiment by noise, which affects the three-photon scheme more strongly, so that the best operating points are almost always obtained with the two-photon vacuum-conditioned scheme. 

A natural perspective of this work is the extension to target states with more than two photons, for which we provide some indications. For two photons, the Takagi singular values provide a complete set of invariants of passive linear optics, at the core of our analysis. For $n>2$, a finite complete set of invariants is known to exist, but its explicit form remains an open problem \cite{Draux2025}. Nevertheless, partial information can still be obtained. For example, in Appendix~\ref{app:nphoton}, we show that the spectrum of the one-particle reduced density matrix yields an upper bound on the fidelity achievable by preparation with passive linear optics of arbitrary $n$-photon states, which reduces to the overlap law, and is therefore tight, for two photons.

Moreover, on the experimental side, the extension to larger systems requires more efficient characterization tools. While full tomography is practical for the Hilbert-space dimensions considered here, its cost grows rapidly with the number of photons and modes. An alternative approach for larger systems is provided by photonic classical shadows \cite{Thomas2026}, which can yield efficient estimates of quantities such as the fidelity with specific target states, with rigorous confidence intervals. 

Overall, our results show that the choice of a heralding scheme cannot be based only on its ability to prepare the target state exactly and that fidelity, success probability, and robustness to experimental imperfections must be considered together. 

\begin{acknowledgments}
We acknowledge funding from the European Union's Horizon Europe research and innovation program under EPIQUE Project (Grant Agreement No. 101135288), from PNRIC `Q-SUD' (1\_16868501004\_0001741), Action 1.1.2 `Q-SUD' (1741\_QIIR112\_00051), from ICSC -- Centro Nazionale di Ricerca in High Performance Computing, Big Data and Quantum Computing, funded by European Union -- NextGenerationEU and from the PNRR MUR project PE0000023-NQSTI (Spoke 4).
The fabrication of the integrated photonic processor was partially performed at PoliFAB, the micro- and nanofabrication facility of Politecnico di Milano (www.polifab.polimi.it). F.C. and R.O. would like to thank the PoliFAB staff for the valuable technical support.
\end{acknowledgments}

\bibliography{main.bib}
\bibliographystyle{apsrev4-2}

\appendix

\section{Proof of the overlap law}\label{app:overlap}

In this appendix, we prove the overlap law of Eq.~\eqref{eq:overlap_law}. To do so, we write the input and target states as
\begin{equation}
B_{\rm in} = V \Lambda_{\bm{s}} V^T, \qquad B_{\rm tar} = W \Lambda_{\bm{t}} W^T,
\end{equation}
where $V, W \in \mathcal{U}(m)$, and $\Lambda_{\bm{s}} = \mathrm{diag}(s_1, \dots, s_m)$ and $\Lambda_{\bm{t}} = \mathrm{diag}(t_1, \dots, t_m)$ contain non-negative real Takagi singular values. Under a passive linear optical transformation $U \in \mathcal{U}(m)$, the input coefficient matrix is mapped to $B(U) = U^T B_{\rm in} U$. The fidelity between the transformed state and the target state is given by the Hilbert--Schmidt inner product:
\begin{equation}
F(U) =  \left| \mathrm{Tr}\left( B(U)^\dagger B_{\rm tar} \right) \right|^2 =  \left| \mathrm{Tr}\left( U^\dagger B_{\rm in}^\dagger U^* B_{\rm tar} \right) \right|^2.
\end{equation}
Substituting the Takagi factorizations into the inner product yields:
\begin{equation}
\begin{aligned}
&\mathrm{Tr}\left( U^\dagger B_{\rm in}^\dagger U^* B_{\rm tar} \right) = \mathrm{Tr}\left( U^\dagger V^* \Lambda_{\bm{s}} V^\dagger U^* W \Lambda_{\bm{t}} W^T \right) \\
&= \mathrm{Tr}\left( \Lambda_{\bm{s}} \left( V^\dagger U^* W \right) \Lambda_{\bm{t}} \left( V^\dagger U^* W \right)^T \right).
\end{aligned}
\end{equation}
Defining the unitary matrix $R = V^\dagger U^* W \in \mathcal{U}(m)$, the overlap takes the form
\begin{equation}
\mathrm{Tr}\left( B(U)^\dagger B_{\rm tar} \right)
= \sum_{i,j=1}^m s_i t_j R_{ij}^{2}.
\end{equation}
To find its maximum, we note that, since $R$ is unitary, the matrix with entries $|R_{ij}|^2$ has all rows and columns summing to one, i.e., it is doubly stochastic. Therefore,
\begin{equation}
\left|\sum_{i,j=1}^m s_i t_j R_{ij}^{2}\right|\leq\sum_{i,j=1}^m s_i t_j |R_{ij}|^2.
\end{equation}
The right-hand side is linear in the doubly stochastic matrix $|R_{ij}|^2$, so its maximum is attained at a permutation matrix (Birkhoff--von Neumann theorem \cite[Theorem~2.A.2]{Marshall2011}). Moreover, since both $\bm{s}$ and $\bm{t}$ are ordered decreasingly, the rearrangement inequality \cite[Proposition~6.A.3]{Marshall2011} implies that the identity permutation is optimal. The overlap is therefore bounded by $\sum_i s_i t_i$, and the bound is saturated by choosing $R=\mathbb{I}$, which gives
\begin{equation}
V^\dagger U^* W = \mathbb{I}
\qquad\implies\qquad
U_{\rm opt} = V^* W^T.
\end{equation}
Substituting $U_{\rm opt}$ into $B(U)$ aligns the Takagi bases of the input and target states, yielding $B(U_{\rm opt}) = W\Lambda_{\bm{s}}W^T$. Therefore, the maximum fidelity is $\left| \mathrm{Tr}\left( \Lambda_{\bm{s}} \Lambda_{\bm{t}} \right) \right|^2 = \left( \sum_{i} s_i t_i \right)^2$, which completes the proof of Eq.~\eqref{eq:overlap_law}.

\section{Maximum success probability and Pareto frontier for vacuum heralding}\label{app:vacuum}

In this appendix, we derive the maximum success probability of Eq.~\eqref{eq:P0_vacuum} and the Pareto frontier of Eq.~\eqref{eq:Pareto_vacuum} for the vacuum-heralded scheme HLO$(2,m+k,\ket{0}^{\otimes k})$, with $k\geq1$.

\textit{Upper bound on the success probability.} As discussed in Sec.~\ref{sec:vacuum}, the unnormalized heralded state is described by $B_{\rm out}=A^TB_{\rm in}A$, where $A$ is the $2\times m$ block of $U$ connecting the two input modes to the data modes. If the scheme prepares exactly a state with Takagi vector $\bm s$, the singular values of $B_{\rm out}$ are $\sqrt{P_{\rm succ}}\,s_i$. On the other hand, for any $A$, the largest singular value of the output matrix satisfies
\begin{equation}
\begin{aligned}
\sqrt{P_{\rm succ}}\,s_1&=\sigma_1\!\left(A^TB_{\rm in}A\right)\le\sigma_1(A)^2\,\sigma_1(B_{\rm in})\\
&=\frac{\sigma_1(A)^2}{\sqrt{2}}\le\frac{1}{\sqrt{2}},
\end{aligned}
\end{equation}
where the last inequality follows from the fact that $A$ is a submatrix of the unitary $U$, so that $\sigma_1(A) \le 1$. Therefore, $P_{\rm succ}\le1/(2s_1^2)$ for any number of data modes $m$ and of ancillary modes $k$.

\textit{Optimal configuration.} We now show that this bound is attained with a single ancillary mode. Since passive transformations on the data modes do not change the success probability, we can work in the canonical frame in which the Takagi basis of the prepared state is the computational one. Consider first $m=2$ and $k=1$, and let $r=s_2/s_1\in[0,1]$. We parameterize $A = Q^* \operatorname{diag}(\sigma_1, \sigma_2)$, where $\sigma_1, \sigma_2$ are the singular values of $A$, and
\begin{equation}
Q = \frac{1}{\sqrt{2}}\begin{pmatrix} 1 & 1 \\ i & -i \end{pmatrix}.
\end{equation}
Evaluating $A^T B_{\rm in} A$ yields
\begin{equation}
A^T B_{\rm in} A = \frac{1}{\sqrt{2}} \begin{pmatrix} -i \sigma_1^2 & 0 \\ 0 & i \sigma_2^2 \end{pmatrix}.
\end{equation}
Choosing $\sigma_1=1$ and $\sigma_2=\sqrt{r}$, the output state has Takagi vector proportional to $(1,r)$, i.e., equal to $\bm s$, and success probability $P_{\rm succ}=(1+r^2)/2=1/(2s_1^2)$. The remaining relative phase between the two diagonal entries can be removed by a passive phase shift on the second data mode, which does not affect the success probability. In this case,
\begin{equation}
A=Q^*\operatorname{diag}(1,\sqrt{r})= \frac{1}{\sqrt{2}}
\begin{pmatrix}
1 & \sqrt{r}\\
-i & i\sqrt{r}
\end{pmatrix},
\end{equation}
and a compatible completion to a $3\times3$ unitary is
\begin{equation}
U_0=
\begin{pmatrix}
A & v\\
w^T & u
\end{pmatrix},
\end{equation}
with
\begin{equation}
v=
\frac{\sqrt{1-r}}{\sqrt{2}}
\begin{pmatrix}
1\\
i
\end{pmatrix},
\quad
w^T=
\begin{pmatrix}
0&\sqrt{1-r}
\end{pmatrix},
\quad
u=-\sqrt{r}.
\end{equation}
For $m>2$ data modes and $k\geq1$ ancillary modes, the same construction is embedded in the first two data modes and in one ancillary mode, while all the other modes are left untouched. The output matrix $B_{\rm out}$ is then the two-mode one padded with zeros, and the bound $P_0(\bm s)=1/(2s_1^2)$ is attained for any $m$ and $k\geq1$.

\textit{Pareto frontier.} Since the scheme can only prepare states with Takagi vector $\bm s=(s_1,s_2,0,\dots,0)$, we write $\bm s=(\cos\theta,\sin\theta,0,\dots,0)$, with $0\le\theta\le\pi/4$ as required by the ordering of the Takagi singular values. Similarly, we write the projected target vector of Sec.~\ref{sec:vacuum} as $\bm t'=(\cos\theta'_t,\sin\theta'_t,0,\dots,0)$, with $0\le\theta'_t\le\pi/4$. The overlap law then gives
\begin{equation}
(\bm s\cdot\bm t)^2=\eta^2(\bm s\cdot\bm t')^2=\eta^2\cos^2(\theta-\theta'_t),
\end{equation}
so that the fidelity constraint $(\bm s\cdot\bm t)^2\geq F^*$ reads
\begin{equation}
|\theta-\theta'_t|\le\delta^*,\qquad \delta^*\equiv\arccos\sqrt{F^*/\eta^2},
\end{equation}
which requires $F^*\le\eta^2$. At the same time, the success probability
\begin{equation}
P_0(\theta)=\frac{1}{2\cos^2\theta}
\end{equation}
is an increasing function of $\theta$ on $[0,\pi/4]$. By Eq.~\eqref{eq:pareto_reduction}, the optimum is therefore obtained by choosing the largest angle compatible with the fidelity constraint,
\begin{equation}
\theta^*=\min\left(\theta'_t+\delta^*,\,\pi/4\right),
\end{equation}
where the upper limit $\theta=\pi/4$ corresponds to $s_1=s_2$. Substituting $\theta^*$ into $P_0$ gives
\begin{equation}\label{eq:Pareto_vacuum_angle}
P_{\rm Pareto}(F^*)=\frac{1}{2\cos^2\!\left[\min\!\left(\theta'_t+\arccos\sqrt{F^*/\eta^2},\,\pi/4\right)\right]}.
\end{equation}
For $\theta'_t+\delta^*<\pi/4$, using $\cos\theta'_t=t_1/\eta$, $\sin\theta'_t=t_2/\eta$, $\cos\delta^*=\sqrt{F^*}/\eta$ and $\sin\delta^*=\sqrt{\eta^2-F^*}/\eta$, we obtain
\begin{equation}
\cos\left(\theta'_t+\delta^*\right)=\frac{t_1\sqrt{F^*}-t_2\sqrt{\eta^2-F^*}}{\eta^2},
\end{equation}
which, substituted into Eq.~\eqref{eq:Pareto_vacuum_angle}, gives Eq.~\eqref{eq:Pareto_vacuum}. In particular, the frontier reaches the deterministic regime $P_{\rm Pareto}=1$ when $\theta'_t+\delta^*\ge\pi/4$, that is, for
\begin{equation}
F^*\le\eta^2\cos^2\!\left(\frac{\pi}{4}-\theta'_t\right)=\frac{(t_1+t_2)^2}{2}=F_{\rm PLO},
\end{equation}
while at $F^*=\eta^2$ it gives $\theta^*=\theta'_t$ and $P_{\rm Pareto}=\eta^2/(2t_1^2)$.

\section{Heralded state and determinant bound with single-photon ancillas}\label{app:photonic}

In this appendix, we derive the structure of the heralded state of Eq.~\eqref{eq:photonic_structure} and the determinant bound on the success probability discussed in Sec.~\ref{sec:photonic}.

\textit{Structure of the heralded state.} We consider $n'$ single photons injected into $n'$ input modes of an interferometer $U\in\mathcal U(m')$, with $m$ data modes and a heralding pattern $\ket{\bm h}$ on the ancillary modes containing $n'-2$ photons in total, so that two photons remain in the data modes. We denote by $A\in\mathbb C^{n'\times m}$ the block of $U$ connecting the occupied input modes to the data modes, by $G$ the block connecting them to the ancillary modes that contain photons in $\ket{\bm h}$, and by $Z$ the block connecting them to the ancillary modes heralded in the vacuum. Since the rows of $U$ are orthonormal,
\begin{equation}\label{eq:photonic_constraint}
AA^\dagger + GG^\dagger + ZZ^\dagger = \mathbb I_{n'}
\quad\implies\quad
AA^\dagger \le \mathbb I_{n'} - GG^\dagger .
\end{equation}
For each pair of input photons $i\neq j$ that reaches the data modes, the remaining $n'-2$ photons must produce the heralding pattern. Collecting these contributions, as in Ref. \cite{deGliniasty2024}, the unnormalized heralded state takes the form of Eq.~\eqref{eq:photonic_structure}, $B_{\rm out} = A^T M A$, where $M$ is a symmetric $n'\times n'$ matrix with vanishing diagonal and
\begin{equation}\label{eq:M_entries}
M_{ij} = \frac{\operatorname{Per}\big(G^{(ij)}\big)}{\sqrt{2\,\bm h!}} ,\qquad i\neq j .
\end{equation}
Here $G^{(ij)}$ is the $(n'-2)\times(n'-2)$ matrix obtained from $G$ by removing the rows $i$ and $j$ and repeating each column as many times as the number of photons detected in the corresponding ancillary mode, while $\bm h!=\prod_k h_k!$. The heralding probability is $P_{\rm succ}=\operatorname{Tr}(B_{\rm out}^\dagger B_{\rm out})$.

\textit{Determinant bound.} The minimal case $n'=m$, in which the number of input photons equals the number of data modes, admits a general upper bound on the success probability. For a target state with Takagi vector $\bm s$, the singular values of $B_{\rm out}$ are $\sqrt{P_{\rm succ}}\,s_i$, so that
\begin{equation}
|\det B_{\rm out}|=P_{\rm succ}^{m/2}\,s_1\cdots s_m.
\end{equation}
Moreover, since $A$ is now square, Eq.~\eqref{eq:photonic_structure} gives $|\det B_{\rm out}|=|\det A|^2|\det M|$, and Eq.~\eqref{eq:photonic_constraint} implies
\begin{equation}
|\det A|^2=\det(AA^\dagger)\le\det(\mathbb I_{n'}-GG^\dagger).
\end{equation}
Therefore, any configuration that prepares the target state exactly satisfies
\begin{equation}\label{eq:det_bound}
P_{\rm succ}^{m/2}\,s_1\cdots s_m\ \le\ \max_{G}\ \det\!\left(\mathbb I_{n'}-GG^\dagger\right)\left|\det M(G)\right| .
\end{equation}
The heralding scheme enters only through the right-hand side, which is an optimization over the amplitudes towards the ancillary modes with photons. In particular, vacuum ancillas only tighten the constraint of Eq.~\eqref{eq:photonic_constraint}, so they cannot increase the bound. Vacuum ancillas can nonetheless increase $P_0$ itself. Indeed, considering for example the HLO$(3,5,\ket{1,0})$ scheme, one finds that for any target state its success probability is at least the larger of those of HLO$(3,4,\ket{1})$ and HLO$(2,4,\ket{0})$. In fact, this scheme includes HLO$(3,4,\ket{1})$, by decoupling the additional ancillary mode, and HLO$(2,4,\ket{0})$, by sending one of the three photons directly to the ancillary mode where it has to be detected. For instance, for the target state $\ket{2,0,0}$ we find numerically $P_0=1/3$ with HLO$(3,4,\ket{1})$, while HLO$(3,5,\ket{1,0})$, through HLO$(2,4,\ket{0})$, reaches the higher value $P_0=1/2$.

As a first example, for $n'=m=2$ with vacuum heralding, $|\det M|=|\det B_{\rm in}|=1/2$ and Eq.~\eqref{eq:det_bound} gives $P_0\le 1/(2s_1s_2)$. Compared with the exact result $P_0=1/(2s_1^2)$ of Eq.~\eqref{eq:P0_vacuum}, the bound is saturated only for $s_1=s_2$. In general, Eq.~\eqref{eq:det_bound} is therefore tight only at specific points, and it becomes less informative when $s_1\cdots s_m\to0$.

\textit{A single ancilla heralding $n'-2$ photons.} We now consider the family HLO$(n',n'+k,\ket{n'-2}\ket{0}^{\otimes(k-1)})$, with $n'$ input photons, $m=n'$ data modes, and $k$ ancillary modes, one of which detects $n'-2$ photons while the others are heralded in the vacuum. In this case $G=\bm g$ is a single column, the permanent reduces to a product, and
\begin{equation}
M_{ij}=\sqrt{\frac{(n'-2)!}{2}}\prod_{l\neq i,j}g_l .
\end{equation}
Writing
\begin{equation}
M=\sqrt{\frac{(n'-2)!}{2}}\;(g_1\cdots g_{n'})\,\operatorname{diag}(\bm g)^{-1}(J-\mathbb I)\operatorname{diag}(\bm g)^{-1},
\end{equation}
where $J$ is the all-ones matrix, and using $|\det(J-\mathbb I)|=n'-1$, we obtain
\begin{equation}
|\det M| = (n'-1)\left(\frac{(n'-2)!}{2}\right)^{n'/2}|g_1\cdots g_{n'}|^{\,n'-2} .
\end{equation}
With $x=|\bm g|^2$, the constraint gives $\det(\mathbb I_{n'}-GG^\dagger)=1-x$, while the inequality between arithmetic and geometric means gives $|g_1\cdots g_{n'}|\le (x/n')^{n'/2}$. Maximizing $(1-x)\,x^{a}$, with $a=n'(n'-2)/2$, at $x^*=a/(a+1)$, Eq.~\eqref{eq:det_bound} becomes
\begin{equation}\label{eq:det_bound_family}
P_0^{n'/2}\,s_1\cdots s_{n'}\ \le\ \frac{(n'-1)\,\big[(n'-2)!/2\big]^{n'/2}\,a^{a}}{(a+1)^{a+1}\,n'^{\,a}} ,
\end{equation}
independently of the number of vacuum ancillas. For every $n'$, the bound is attained at one point. Indeed, for a uniform $\bm g$ with $|\bm g|^2=a/(a+1)$ and a single ancillary mode, all the inequalities above are saturated, and the heralded state has Takagi vector
\begin{equation}
\bm s\propto\left(1,\dots,1,\frac{2(n'-1)}{n'^2-2n'+2}\right),
\end{equation}
where Eq.~\eqref{eq:det_bound_family} holds with equality.

As an example, we consider the scheme HLO$(3,4,\ket{1})$ investigated in our experiments, for which $n'=m=3$, $k=1$, and $a=3/2$. In this case, Eq.~\eqref{eq:det_bound_family} reads
\begin{equation}
P_0^{3/2}\,s_1s_2s_3\ \le\ \frac{\sqrt{10}}{125}.
\end{equation}
The bound is attained for target states with Takagi vector $ \bm s=(5,5,4)/\sqrt{66}$, which are prepared exactly with $P_0=33/125$ using a uniform $\bm g$ with $|\bm g|^2=3/5$. We also verified numerically that the maximum success probability of HLO$(3,4,\ket{1})$, obtained by optimizing the interferometer on a grid of rank-three Takagi vectors, never exceeds the bound, and that it reaches the bound at $\bm s=(5,5,4)/\sqrt{66}$. This provides an independent check of the numerical optimization used to construct the Pareto frontiers of this scheme.

When the $n'-2$ heralded photons are distributed over several ancillary modes, the entries of $M$ are genuine permanents and the maximization in Eq.~\eqref{eq:det_bound} involves more parameters, although it remains a low-dimensional problem. Finally, the determinant bound relies on the matrix structure of two-photon states, and does not extend directly to target states with more than two photons.

\section{Experimental details}\label{app:experimental}

In this appendix, we provide further details on the experimental platform, on the analysis of the measured data, and on the noise model used to simulate the experiments.

\textit{Single-photon sources and demultiplexing.} The experiments were performed with two different single-photon sources, both based on self-assembled InGaAs quantum dots embedded in electrically controlled microcavities, kept at cryogenic temperature, and emitting at a wavelength of approximately $930$~nm. The first source, used for the tomography benchmark and for the experiments on two-mode target states, is excited resonantly and operates in the resonance fluorescence regime \cite{Gazzano2013, Somaschi2016, Ollivier2020}. In this case, the residual pump laser is suppressed with a standard cross-polarization scheme, consisting of a half-wave plate, a quarter-wave plate, and a Glan--Thompson polarizer, as depicted in Fig.~\ref{fig:exp-apparatus}-(a). The second source, used for the experiments on three-mode target states, is operated with the longitudinal acoustic phonon-assisted excitation scheme \cite{Thomas2021}, in which the excitation laser is slightly blue-detuned with respect to the emitted photons, so that the residual laser light can be separated from the single-photon signal with narrowband spectral filters. In both cases, the stream of single photons is then converted into multi-photon states by an active time-to-space demultiplexer based on an acousto-optic modulator, which routes photons emitted at different times into distinct spatial modes. Temporal synchronization and polarization matching between the photons are ensured by tuned delay lines and polarization controllers. The two main imperfections of the resulting multi-photon states are multi-photon emission, quantified by the second-order autocorrelation function $g^{(2)}(0)$, and partial distinguishability, quantified by the average pairwise Hong--Ou--Mandel visibility $V$ between the photons injected into the circuit. For the first source, we measured $g^{(2)}(0) \sim 4\%$ and $V\sim 0.88$, while for the second source we measured $g^{(2)}(0) \sim 1\%$ and $V\sim 0.89$.

\textit{Photonic integrated circuit.} The eight-mode PIC, fabricated by femtosecond laser waveguide writing in glass \cite{Corrielli2021,Pentangelo2024}, consists of a rectangular mesh of $28$ tunable beam splitters and phase shifters, arranged according to the scheme of Ref. \cite{Clements2016}. Its reconfigurability is achieved through thermo-optic phase shifters fabricated on the device's surface \cite{Ceccarelli2020,Albiero2022}, whose response is calibrated with coherent laser light at approximately the same wavelength as the single photons.

\textit{Pseudo-photon-number-resolving detection and data analysis.} Photons are detected by superconducting nanowire single-photon detectors, which do not resolve the number of photons. To detect events with two photons in the same data mode, each data mode is split into two detection channels by an in-fiber balanced beam splitter, so that two photons in the same mode are detected in different channels with probability $1/2$. Since at most one photon is expected in the ancillary mode of HLO$(3,4,\ket{1})$, this mode is instead connected to a single detector, as shown in Fig.~\ref{fig:exp-apparatus}-(d). For each measurement setting, we collect the coincidence counts of the events in which all photons are detected in distinct channels, and we post-select the events compatible with the heralding scheme. For PLO and for the vacuum-heralded schemes, we retain the two-fold coincidences with both photons in the data modes, which implements the heralding on the vacuum. For HLO$(3,4,\ket{1})$, we retain the three-fold coincidences with one photon in the ancillary mode and the other two in the channels of the three data modes. The coincidence counts are first corrected by efficiency factors calibrated independently for each detection channel. Then, the counts associated with each Fock configuration $\ket{n_1,\dots,n_m}$ of the data modes are obtained by summing over all the detection patterns compatible with it, and are corrected by the combinatorial factor
\begin{equation}
\mathcal{C}=\left[\left(\frac{1}{2}\right)^{n}\prod_{j=1}^{m}\binom{2}{n_j}n_j!\right]^{-1},
\end{equation}
which accounts for the probability of the detection patterns associated with each configuration, where $n=2$ is the number of photons in the data modes. The corrected counts are finally normalized to obtain the output probabilities used in the maximum-likelihood reconstruction of Appendix~\ref{app:tomography}. The uncertainties on the reconstructed states are dominated by the Poissonian statistics of the coincidence counts, and are estimated through a Monte Carlo resampling procedure. Specifically, we generate several synthetic datasets by sampling each coincidence count from a Poisson distribution centered at its measured value, and we repeat the full analysis, including the maximum-likelihood reconstruction, for each of them. The uncertainty on each fidelity is then given by the standard deviation over the resampled datasets, and is reported as error bars in Fig.~\ref{fig:resultsB}.

\textit{Noise model.} To simulate the experiments, we use a noise model that accounts for partial photon distinguishability and multi-photon emission from the source. Partial distinguishability is described following Ref. \cite{Tichy2015}, where multiphoton interference is determined by the Gram matrix $S_{ij}=\braket{\psi_i}{\psi_j}$ of the internal states of the photons, with pairwise overlaps determined by the measured visibility $V$ and $g^{(2)}(0)$. Multi-photon emission is modeled by describing each input mode with the mixed state
\begin{equation}
\rho=p_1\ket{1}\bra{1}+p_2\ket{1,\tilde 1}\bra{1,\tilde 1},
\end{equation}
where $\ket{1,\tilde 1}$ contains, besides the signal photon, a noise photon fully distinguishable from it, and the probabilities $p_1$ and $p_2=1-p_1$ are determined from the measured $g^{(2)}(0)$, while the finite brightness of the source is included in the optical losses. Optical losses are included as a uniform transmission for all modes. For a fixed number of input photons, uniform losses would only reduce the event rate, without affecting the post-selected output probabilities. In the presence of multi-photon emission, which is included in our noise model, they instead allow events with an additional noise photon to pass the post-selection on the number of detected photons, thus affecting the reconstructed output probabilities. Moreover, the unitary transformations implemented by the circuit are assumed to be ideal. For each experiment, the simulated output probabilities are computed for all the tomographic settings and processed with the same post-selection and maximum-likelihood reconstruction procedure as the experimental data, yielding the fidelities $F_{\rm noise}$ reported in Figs.~\ref{fig:resultsNL} and~\ref{fig:resultsB}.

\section{Details on quantum state tomography}\label{app:tomography}

In this appendix, we describe the tomographic reconstruction procedure used throughout this work, and we report the full results of the benchmark on states generated by passive linear optics.

As mentioned in the main text, we follow the tomographic approach of Ref. \cite{Banchi2018}, in which the state is reconstructed from photon counting after a set of randomized linear-optical transformations. According to their prescription, the minimal number of required measurement settings using passive linear optics is lower-bounded by
\begin{equation}
R_{n,m} = \binom{n+m}{n} - \binom{n+m-2}{m},
\label{eq: R(N,M)}
\end{equation}
which reduces to $R_{2,m} = \frac{1}{2}m(m+3)$ for two-photon configurations. In our experiments, the tomographic operators are chosen at random, by sampling Haar-random unitaries acting on the data modes, and we use the minimal number of operators determined by Eq.~\eqref{eq: R(N,M)}, validated through numerical simulations.

The density matrix of the prepared state is then reconstructed from the measured output distributions. This is done following the maximum-likelihood (MaxLik) procedure, a commonly used technique in statistical inference of quantum states \cite{MaxLik}. Its principle of operation is to find the quantum state that is most likely to generate the observed data. This process is often performed by an iterative algorithm that minimizes a convex function and is therefore guaranteed to generate a unique solution in most cases of interest. This method starts by decomposing the density matrix in a basis of linearly independent operators,
\begin{equation}
\rho = \sum_i r_i E_i ,
\end{equation}
where $\{E_i\}$ spans the space of Hermitian operators acting on the Hilbert space $\mathcal{H}_{n,m}$ of Sec.~\ref{sec:background}, whose dimension is $D=\binom{n+m-1}{n}$. The coefficients $r_i$ are then determined by maximizing the likelihood of observing the measured data. A key advantage of the maximum-likelihood approach is that physical constraints can be imposed directly during the optimization. In particular, the reconstructed state is required to satisfy
$\rho \geq 0,$ and $\mathrm{Tr}(\rho)=1$, ensuring that the resulting estimate corresponds to a physical quantum state. This contrasts with linear inversion methods, which may yield non-physical density matrices in the presence of experimental noise. Alternatively, as mentioned in the Introduction, the same type of randomized measurements can be processed with photonic classical shadows \cite{Thomas2026}, which enable unbiased estimation of the fidelity with a pure target state. Note that while our protocol employs a minimal number of measurement settings with many samples per setting, the classical shadows approach is most effective when dealing with many random unitaries, each with few samples.

\begin{figure}[ht!]
    \centering
    \includegraphics[width=0.99\linewidth]{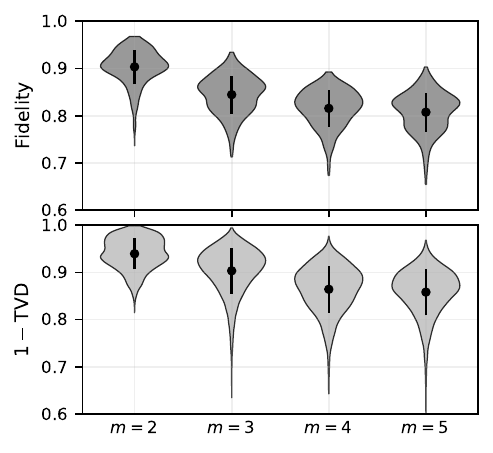}
    \caption{\textbf{Tomography benchmark for passive linear optics.} Distributions of the reconstruction fidelity between the target and reconstructed states, together with the distributions of $1-\mathrm{TVD}$ evaluated over all tomographic measurement settings, for two photons and an increasing number of modes ($m=2,\ldots,5$). Black markers and bars indicate the mean and standard deviation of each distribution.}
    \label{fig:resultsA}
\end{figure}

Finally, in the benchmark of Sec.~\ref{sec:experiment}, the target states are generated by sampling Haar-random unitaries $U\in\mathcal{U}(m)$ acting on the optical modes. For the $m=5$ case, the available interferometer depth does not allow simultaneous implementation of Haar-random state preparation and full tomography over five modes. We therefore generate the target states using a shallower three-layer circuit while keeping the tomography protocol unchanged. The full distributions of the reconstruction fidelities and of the $1-\mathrm{TVD}$ values, whose averages are reported in Table~\ref{tab:tom-results}, are shown in Fig.~\ref{fig:resultsA}.
\begin{table}[ht!]
\centering
\begin{tabular}{||cc||c|c|c|c||}
\hline
$n$ & $m$ & $\#$ States & Haar Random & $1-\mathrm{TVD}$ & Fidelity \\
\hline
$2$ & $2$ & $1000$    & \checkmark    & $0.940\pm0.033$ & $0.904\pm0.037$ \\
$2$ & $3$ & $600$     & \checkmark    & $0.903\pm0.048$ & $0.845\pm0.040$ \\
$2$ & $4$ & $403$     & \checkmark    & $0.864\pm0.049$ & $0.816\pm0.039$ \\
$2$ & $5$ & $230$     &  \ding{55}   & $0.858\pm0.049$ & $0.807\pm0.042$ \\
\hline
\end{tabular}
\caption{\textbf{Summary of the tomography benchmark for passive linear optics.} Average fidelity and $1-\mathrm{TVD}$ for random two-photon states in the passive linear-optical orbit. The $1-\mathrm{TVD}$ values correspond to averages over all tomographic configurations. In the case $n=2$, $m=5$, the depth of the circuit did not allow for the generation of fully Haar-random matrices for the state preparation.}
\label{tab:tom-results}
\end{table}
\section{One-particle reduced density matrix bound for $n$-photon states}\label{app:nphoton}

In this appendix, we discuss how some of the results obtained for two-photon states can be extended to states with an arbitrary number of photons $n$. While the overlap law of Eq.~\eqref{eq:overlap_law} relies on the Takagi decomposition, which is specific to two-photon states, we derive here a generalization in the form of an upper bound on $F_{\rm PLO}$ for arbitrary pure $n$-photon states in $m$ modes, based on the normalized one-particle reduced density matrix (1-RDM). Unlike the two-photon case, where the Takagi singular values completely characterize the orbit under passive linear optics, for $n > 2$ the one-particle spectrum generally does not provide a complete set of orbit invariants. Nevertheless, it provides useful invariants for characterizing passive linear-optical state conversion. For an $n$-photon pure state $|\psi\rangle$ in the $n$-photon sector of $m$ modes, the 1-RDM is defined by tracing out $n-1$ particles from the full $n$-particle density operator:
\begin{equation}\rho^{(1)} = \mathrm{Tr}_{2,\dots,n}\bigl(|\psi\rangle\langle\psi|\bigr),
\end{equation}
with $\mathrm{Tr}\rho^{(1)} = 1$. In the single-particle mode basis $\{|i\rangle\}$, its matrix elements are:
\begin{equation}
\rho^{(1)}_{ij} = \langle i|\rho^{(1)}|j\rangle = \mathrm{Tr} [\rho^{(1)}|j\rangle\langle i|].
\end{equation}
We now relate this first-quantized definition to the bosonic creation and annihilation operators. The single-particle operator $|j\rangle\langle i|$, when lifted to the $n$-particle Hilbert space, acts on each of the $n$ particles. Its corresponding many-particle operator, which in second quantization is represented by $a_j^\dagger a_i$, is therefore obtained by summing $|j\rangle\langle i|$ over all particles. Hence,
\begin{equation}
\langle\psi|a_j^\dagger a_i|\psi\rangle = n \, \mathrm{Tr} [\rho^{(1)}|j\rangle\langle i|] \implies \rho^{(1)}_{ij} = \frac{1}{n} \langle\psi|a_j^\dagger a_i|\psi\rangle,
\end{equation}
where permutation symmetry of the bosonic state implies that all $n$ single-particle contributions have the same expectation value. We can now determine how the 1-RDM transforms under a passive linear-optical transformation. We retain the convention introduced in the main text, according to which $U_{ij}$ is the transition amplitude from input mode $i$ to output mode $j$, and the creation operators transform according to:
\begin{equation}
\Gamma_n(U) a_i^\dagger \Gamma_n(U)^\dagger = \sum_j U_{ij} a_j^\dagger.
\end{equation}
Using the second-quantized expression of the 1-RDM, the elements of $\rho^{(1)}(U)$ obtained after linear optical evolution are given by:
\begin{equation}
\begin{aligned}
& \left[\rho^{(1)}(U)\right]_{ij}  = \frac{1}{n}\langle\psi(U)|a_j^\dagger a_i|\psi(U)\rangle = \\&=\frac{1}{n} \sum_{k,l} U_{kj}^* U_{li} \langle\psi|a_k^\dagger a_l|\psi\rangle =\\ &= \sum_{k,l} U_{kj}^* U_{li} \rho^{(1)}_{lk} = \left[ U^T\rho^{(1)}U^* \right]_{ij}.\end{aligned}
\end{equation}
Since $U^T=(U^*)^{-1}$, the spectrum of $\rho^{(1)}$ is invariant under passive linear-optical transformation, as already noted in Refs. \cite{Rodari2025,Yang2025,Parellada2026}. Denoting the eigenvalues of $\rho^{(1)}$ by
\begin{equation}
\lambda_1\geq\lambda_2\geq\cdots\geq\lambda_m\geq0,
\qquad
\sum_{i=1}^{m}\lambda_i=1,
\end{equation}
we obtain a set of $m$ one-body spectral invariants, subject to one normalization constraint. These invariants provide a fidelity bound even when they do not completely characterize the optical orbit. Consider an input state $|\psi_{\rm in}\rangle$ and a target state $|\psi_{\rm tar}\rangle$. For a given linear-optical transformation $U$, let $|\psi(U)\rangle$ be the evolved state. The fidelity with the target state after linear-optical evolution is
\begin{equation}
F(U)=|\langle\psi_{\rm tar}|\psi(U)\rangle|^2.
\end{equation}
Since the one-particle reduced density matrix is obtained from the global state by a partial trace, the monotonicity of quantum fidelity under completely positive trace-preserving maps yields
\begin{equation}
F(U)\leq F\left(\rho_{\rm tar}^{(1)},\rho^{(1)}(U)\right) = F\left(\rho_{\rm tar}^{(1)},U^T\rho_{\rm in}^{(1)}U^*\right),
\end{equation}
where the fidelity between two density matrices is defined as $F(\rho,\sigma)=\left(\mathrm{Tr}\sqrt{\sqrt{\rho}\sigma\sqrt{\rho}}\right)^2$.
Optimizing over all passive transformations $U \in \mathcal{U}(m)$ gives
\begin{equation}
F_{\rm PLO}=\max_{U\in\mathcal{U}(m)}F(U)
\leq
\max_{U\in\mathcal{U}(m)}F\left(\rho_{\rm tar}^{(1)},
U^T\rho_{\rm in}^{(1)}U^*
\right).
\end{equation}
The remaining optimization is now purely a one-particle problem. Let the spectral decompositions of the two reduced density matrices be
\begin{equation}
\rho_{\rm in}^{(1)}=V_{\rm in}\Lambda_{\rm in}V_{\rm in}^\dagger,
\qquad
\rho_{\rm tar}^{(1)}=V_{\rm tar}\Lambda_{\rm tar}V_{\rm tar}^\dagger,
\end{equation}
with
\begin{equation}
\begin{aligned}
\Lambda_{\rm in}&=\mathrm{diag}\left(\lambda_1^{\rm in},\ldots,\lambda_m^{\rm in}\right),\\
\Lambda_{\rm tar}&=\mathrm{diag}\left(\lambda_1^{\rm tar},\ldots,\lambda_m^{\rm tar}\right).
\end{aligned}
\end{equation}
To evaluate the maximum, we write the fidelity between two density matrices as
\begin{equation}
F(\rho,\sigma)=\left(\mathrm{Tr}\left|\sqrt{\rho}\sqrt{\sigma}\right|\right)^2=\left(\sum_{i=1}^m\sigma_i\!\left(\sqrt{\rho}\sqrt{\sigma}\right)\right)^2,
\end{equation}
where $\sigma_i(\cdot)$ denote the singular values in decreasing order. Since the singular values of $\sqrt{\rho}$ and $\sqrt{\sigma}$ are the square roots of their eigenvalues, Horn's inequality for the singular values of a product, combined with the fact that log-majorization implies weak majorization \cite[Theorem~9.H.1 and 5.A.2.b]{Marshall2011}, gives
\begin{equation}
\sum_{i=1}^m\sigma_i\!\left(\sqrt{\rho_{\rm tar}^{(1)}}\sqrt{U^T\rho_{\rm in}^{(1)}U^*}\right)\leq\sum_{i=1}^{m}\sqrt{\lambda_i^{\rm in}\lambda_i^{\rm tar}}
\end{equation}
for any $U$, since $U^T\rho_{\rm in}^{(1)}U^*$ has the same spectrum as $\rho_{\rm in}^{(1)}$.

The bound is attained by the unitary alignment $U=V_{\rm in}^*V_{\rm tar}^T$, which makes the two reduced density matrices diagonal in the same basis, with eigenvalues ordered in the same way. Therefore,
\begin{equation}
\max_{U\in\mathcal{U}(m)}F\left(\rho_{\rm tar}^{(1)},U^T\rho_{\rm in}^{(1)}U^*\right)=
\left(\sum_{i=1}^{m}\sqrt{\lambda_i^{\rm in}\lambda_i^{\rm tar}}\right)^2.
\end{equation}
We therefore obtain the upper bound
\begin{equation}\label{eq:F_LO_1RDM_bound}
F_{\rm PLO}\leq F^{(1)}=
\left(\sum_{i=1}^{m}\sqrt{\lambda_i^{\rm in}\lambda_i^{\rm tar}}\right)^2.
\end{equation}
A related bound on the distance between the output and target states, based on the distance between the spectra of linear-optical invariants such as the 1-RDM, was derived in Ref. \cite{Parellada2026}. For two photons, the 1-RDM is directly related to the matrix $B$ of Eq.~\eqref{eq: 2photon},
\begin{equation}
\langle\psi|a_j^\dagger a_i|\psi\rangle=2(BB^\dagger)_{ij},
\end{equation}
so that $\rho^{(1)}=BB^\dagger$ and its eigenvalues are the squared Takagi singular values, $\lambda_i^{\rm in}=s_i^2$ and $\lambda_i^{\rm tar}=t_i^2$. Equation~\eqref{eq:F_LO_1RDM_bound} then reduces exactly to the overlap law of Eq.~\eqref{eq:overlap_law}, which explains why the bound is tight in this case. For $n>2$, however, the spectrum of $\rho^{(1)}$ is generally not a complete set of invariants. Distinct $n$-photon states can possess identical one-particle spectra while belonging to different linear-optical orbits. In this case, the difference $\Delta F=F^{(1)}-F_{\rm PLO}\geq0$ quantifies the residual obstruction to state conversion that is invisible at the one-particle level and reflects information contained in higher-order correlations that is not captured by the 1-RDM.

\end{document}